\documentclass[a4paper,11pt]{article}

\usepackage[vmargin=1in]{geometry}
\usepackage{float}
\usepackage{enumitem}
\usepackage{appendix}
\usepackage{xcolor}
\usepackage{microtype}
\usepackage{booktabs,array}
\usepackage{needspace}

\usepackage[utf8]{inputenc}
\usepackage[T1]{fontenc}
\usepackage[english]{babel}
\usepackage{tgpagella}
\usepackage{xspace}
\usepackage{hyphenat}
\usepackage{csquotes}
\usepackage{comment}
\usepackage[showdeletions]{color-edits}
\usepackage[normalem]{ulem}
\usepackage{cancel}

\usepackage{amsmath,amsthm,amssymb,mathtools}
\usepackage{aliascnt}
\usepackage{nicefrac}
\usepackage{dsfont}
\usepackage{complexity}
\usepackage{physics}
\usepackage{graphicx}
\usepackage{subcaption}
\usepackage{tikz}
\usepackage{pgfplots}
\pgfplotsset{compat=1.18}
\usepgfplotslibrary{fillbetween}
\usetikzlibrary{nfold,quantikz2}
\usetikzlibrary{arrows.meta,positioning,fit,backgrounds}

\definecolor{compcolor}{RGB}{33,113,181}
\definecolor{soundlog}{RGB}{107,174,214}
\definecolor{soundpoly}{RGB}{8,81,156}
\allowdisplaybreaks[2]
\theoremstyle{plain}
\newtheorem{theorem}{Theorem}[section]

\newaliascnt{lemma}{theorem}
\newtheorem{lemma}[lemma]{Lemma}
\aliascntresetthe{lemma}

\newaliascnt{proposition}{theorem}

\aliascntresetthe{proposition}

\newaliascnt{corollary}{theorem}
\newtheorem{corollary}[corollary]{Corollary}
\aliascntresetthe{corollary}

\newaliascnt{procedure}{theorem}

\aliascntresetthe{procedure}

\newaliascnt{definition}{theorem}
\newtheorem{definition}[definition]{Definition}
\aliascntresetthe{definition}

\theoremstyle{definition}
\newaliascnt{remark}{theorem}

\aliascntresetthe{remark}

\numberwithin{equation}{section}
\counterwithin{figure}{section}
\counterwithin{table}{section}

\usepackage[breaklinks]{hyperref}
\hypersetup{
  colorlinks = true,
  linkcolor  = blue,
  citecolor  = darkcyan,
  urlcolor   = blue
}

\usepackage{cite}
\usepackage[nameinlink, capitalise]{cleveref}

\crefname{theorem}{Theorem}{Theorems}
\crefname{lemma}{Lemma}{Lemmas}
\crefname{proposition}{Proposition}{Propositions}
\crefname{corollary}{Corollary}{Corollaries}
\crefname{definition}{Definition}{Definitions}
\crefname{procedure}{Procedure}{Procedures}
\crefname{remark}{Remark}{Remarks}
\crefname{app}{Appendix}{Appendices}
\crefname{figure}{Figure}{Figures}

\definecolor{darkcyan}{rgb}{0.0,0.55,0.55}
\definecolor{darkspringgreen}{rgb}{0.09,0.45,0.27}
\definecolor{amethyst}{rgb}{0.6, 0.4, 0.8}

\usepackage{specific_symbols}

\title{\textbf{On the power of unentanglement\\ with LOCC measurements}}
\newcommand{\paperauthor}[2]{%
  {\fontfamily{ppl}\selectfont #1}\\
  {\fontfamily{cmvtt}\selectfont #2}\\
  {\fontfamily{ppl}\selectfont NYU}%
}
\author{%
  \paperauthor{Ainesh Bakshi}{ainesh@nyu.edu}
  \and
  \paperauthor{Marios Rozos}{mr8274@nyu.edu}
}
\date{}

\theoremstyle{plain}

\begin{document}

\pagenumbering{roman}
\begingroup
  \renewcommand{\arraystretch}{1.08} 
  \maketitle
\endgroup
\thispagestyle{empty}

\begin{abstract}
We investigate the power of multiple unentangled quantum provers when the verifier is restricted to local operations and classical communication (LOCC).
We show that any polynomial number of such provers has the same computational power as a single quantum prover. That is, for every polynomially bounded $m$,
\[
 \mathsf{QMA}(m)_{\LOCC}=\mathsf{QMA}.
\]
This settles a question left open by Brandão, Christandl, and Yard (Communications in Mathematical Physics, 2011) concerning the power of unentangled quantum proofs under general LOCC measurements.

Our main technical ingredient is a quantum de Finetti theorem that lets us replace the promise of unentanglement by a symmetry the verifier can enforce. In particular, for a permutation-invariant state on $n$ registers of $q$ qubits each, we show that when $n=\poly(m,q,1/\eps)$, the reduced state on any $m$ registers can be approximated by a mixture $\sum_i p_i \tau_i^{\otimes m}$, i.e. for every LOCC measurement, the relative entropy between the outcome distributions on the reduced state and on this same mixture is at most $\eps$. In contrast,
for unrestricted measurements, it is known that even $2^q$ registers need not suffice. 
\end{abstract}

\clearpage
\pagenumbering{arabic}
\section{Introduction}\label{sec:intro}

A central question in quantum complexity theory is whether two unentangled quantum provers are more powerful than a single quantum prover. In the classical setting, a single prover can always simulate multiple noninteracting provers by concatenating their proofs. The same argument fails in the quantum setting, since a dishonest prover may entangle the two proofs. The study of unentangled proofs has also revealed surprising connections to separability testing~\cite{jeronimo_qma2_2026}, injective tensor norms~\cite{harrow_testing_2013}, polynomial optimization~\cite{brandao_quantum_2013}, the ground-state energy density of mean-field Hamiltonians~\cite{harrow_testing_2013}, and nonlocal games~\cite{natarajan_quantum_2023}.

Kobayashi, Matsumoto and Yamakami~\cite{kobayashi_quantum_2003} introduced the complexity class $\mathsf{QMA}(m)$ to study the power of multiple unentangled provers. In a $\mathsf{QMA}(m)$ protocol, a polynomial-time quantum verifier receives $m$ mutually unentangled proofs of polynomial size and may measure them jointly. Harrow and Montanaro~\cite{harrow_testing_2013} subsequently showed that $\mathsf{QMA}(m)=\mathsf{QMA}(2)$ for every polynomially bounded $m\geq 2$. Whether a single prover suffices, i.e., whether $\mathsf{QMA}(2)=\mathsf{QMA}$, remains a major open problem in the area.

If we believe that two unentangled provers are more powerful than one, must the verifier perform a joint quantum operation on their proofs to exploit this advantage? A natural way to approach this question is to keep the promise of unentanglement fixed and vary the operations available to the verifier. Identifying which of these operations suffice to exploit the promise helps isolate the source of the potential computational advantage of several unentangled provers. To this end, the existing literature considers a hierarchy of increasingly powerful measurement classes, which we describe next.

Starting with the $\mathsf{BELL}$ model~\cite{aaronson_power_2009}, the verifier measures the two proofs independently and processes the outcomes classically. With one-way classical communication ($1$-LOCC), the verifier can use the outcome on the first proof to decide how to measure the second. If the verifier retains part of the first proof in quantum memory, a single reply ($2$-LOCC) can guide a final measurement on that part. The general model of local operations and classical communication (LOCC) allows the verifier to alternate between the proofs for any number of rounds.
For a measurement class $\mathsf M$, we use $\mathsf{QMA}(m)_{\mathsf M}$ to denote the restriction of $\mathsf{QMA}(m)$ to measurements in $\mathsf M$ (Definition~\ref{def:qma-m}). For two proofs, these measurements fit into the following hierarchy:
\[
 \mathsf{BELL}\subseteq 1\text{-}\LOCC\subseteq 2\text{-}\LOCC
 \subseteq\cdots\subseteq\LOCC\subseteq\mathsf{SEP}\subseteq\mathsf{PPT}\subseteq\mathsf{ALL}.
\]

Here $\mathsf{ALL}$ denotes unrestricted measurements. A binary measurement $\{M,\one-M\}$ belongs to $\mathsf{SEP}$ if both operators are separable and to $\mathsf{PPT}$ if both have positive partial transpose. Harrow and Montanaro~\cite{harrow_testing_2013} showed that every $\mathsf{QMA}(m)$ protocol admits a two-proof simulation with a separable accepting operator $M$. The rejecting operator $\one-M$ need not be separable. In their simulation, each prover sends all $m$ proofs. The verifier either runs the original protocol on one message or performs a joint \emph{product test} to detect entanglement within each message. An efficient LOCC product test would therefore reduce the original question to whether $\mathsf{QMA}(2)_{\LOCC}=\mathsf{QMA}$. However, Harrow and Montanaro~\cite[Appendix~D]{harrow_testing_2013} rule out such a test.

At the other end of the hierarchy, Brand\~ao~\cite[Theorem~6.5.2]{brandao_entanglement_2008} showed that $\mathsf{QMA}(m)_{\mathsf{BELL}}=\mathsf{QMA}$ for any constant $m$. Brand\~ao, Christandl and Yard~\cite{brandao_faithful_2011} extended this result to one-way LOCC measurements.\footnote{The original argument claimed a collapse for full LOCC~\cite{brandao_quasipolynomial-time_2011}. As the authors explain in footnote~3 of the corrected version of~\cite{brandao_faithful_2011}, the proof contained a gap in the recursive step extending their bound on conditional mutual information from the one-way LOCC norm to the full LOCC norm.} Brand\~ao and Harrow~\cite{brandao_quantum_2013} established the collapse for polynomially many provers under $\mathsf{BELL}$ measurements, and Li and Smith~\cite{li_quantum_2015} extended it to fully adaptive one-way LOCC measurements.
Thus, despite significant effort, even for two provers, it remained open whether allowing the verifier to revisit a partially measured proof could increase its computational power. This leads us to the following central question:
\begin{quote}
\centering\itshape
What is the computational power of multiple unentangled provers\\
when the verifier is restricted to local operations and classical communication?
\end{quote}

\subsection{Our results}

We show that when the verifier is restricted to local operations and classical communication, a single quantum prover is as powerful as any polynomial number of unentangled quantum provers. Formally,

\begin{theorem}[Power of unentangled provers under LOCC]\label{thm:intro-qma}
For every polynomially bounded $m$,
\[
 \mathsf{QMA}(m)_{\LOCC}=\mathsf{QMA}.
\]
Moreover, given a polynomial-time LOCC verifier receiving $m$ unentangled quantum proofs consisting of $q$ qubits in total, with completeness $c$ and soundness $s$, there exists a polynomial-time verifier receiving a single quantum proof of length $O\!\left(\frac{mq^3}{\eps^4}\right)$,
with completeness at least $c$ and soundness at most $s+\eps$, for any polynomial-time computable $0<\eps<c-s$.
\end{theorem}

Our simulation is particularly simple. For the sake of exposition, consider the case of two provers, each sending a $q/2$-qubit proof. We ask a single prover to send two collections of $k$ quantum registers,
\[
 A_1,\ldots,A_k
 \qquad\text{and}\qquad
 B_1,\ldots,B_k.
\]
The verifier independently samples $i,j\in[k]$ uniformly at random and runs the original verification procedure on $A_i$ and $B_j$. Note, completeness follows immediately since an honest prover can send $k$ copies of each of the two original proofs. To establish soundness, we need to argue that a dishonest prover cannot significantly increase the acceptance probability by entangling all $2k$ registers.

To get intuition for why one might expect such a statement to hold, consider the analogous sampling procedure in the classical setting. Fix the two strings $x,y\in[d]^k$ sent by the prover. Sampling a uniformly random coordinate of $x$ is equivalent to drawing a sample from its empirical distribution $\widehat{p}_x$, and similarly for $y$. Since the verifier chooses the two coordinates independently, we have $(x_i,y_j)\sim\widehat{p}_x\otimes\widehat{p}_y.$
Therefore, even if the prover draws $x,y$ from an arbitrary joint distribution, the resulting distribution on the sampled pair is a mixture of product distributions.

Returning to the quantum setting, let $\Omega$ denote the joint state of the $2k$ registers sent by the prover. The verifier runs the original verification procedure on the state $\rho_{AB}=\frac{1}{k^2}\sum_{i,j=1}^k\Omega_{A_iB_j}$.
Unlike in the classical setting, even after fixing $\Omega$, independently sampling $i$ and $j$ need not yield a product state, since $A_i$ and $B_j$ may be entangled.
Nevertheless, the sampling procedure endows the state with a useful symmetry. Indeed, we can equivalently permute the $A$ and $B$ registers independently and uniformly at random and retain $A_1$ and $B_1$. Thus, $\rho_{AB}$ is the two-register marginal of a state invariant under independent permutations of the two collections. The connection between permutation symmetry and approximate separability is precisely captured by quantum de Finetti theorems.

However, off-the-shelf quantum de Finetti theorems guarantee that for sufficiently large $k$, $\rho_{AB}$ is indistinguishable from a mixture of product states under arbitrary joint measurements.
In our setting, such a guarantee would require an exponentially long proof. Indeed, even with $k=2^{q/4}$ registers, the prover can prepare a state $\Omega$ for which a joint measurement distinguishes $\rho_{AB}$ from every separable state with constant advantage. Therefore, we need a quantum de Finetti theorem that guarantees approximate separability under restricted measurements.

Brand\~ao and Harrow~\cite{brandao_quantum_2013}, and subsequently Li and Smith~\cite{li_quantum_2015}, showed that a dramatic improvement to polynomially many qubits is possible for one-way LOCC measurements. However, the difficulty in extending these results to general LOCC measurements is that the verifier can repeatedly return to a register, using information gleaned from the other registers to decide how to measure it next. Our main technical contribution is a quantum de Finetti theorem that achieves this polynomial dependence even under arbitrary LOCC measurements, irrespective of the number of rounds of interaction.

\begin{theorem}[Quantum de Finetti theorem for LOCC, see Section~\ref{sec:multi}]\label{thm:intro-df}
Let $\Omega$ be a state on $m\geq 2$ collections of $k$ registers each. Suppose that $\Omega$ is invariant under independent permutations of the registers within each collection. Let $\rho$ be the reduced state on one register from each collection and let $q$ be the total number of qubits in these $m$ registers.
For any $0<\eps<1$, if $k\geq Cmq^2/\eps^2$ for a sufficiently large universal constant $C$, then there exists a single mixture of product states
\[
 \sigma=\sum_w p_w\,\sigma_1^w\otimes\cdots\otimes\sigma_m^w
\]
such that for every LOCC measurement $\cM$ on the $m$ registers, the outcome distributions satisfy
\[
 \innerD{\cM(\rho)}{\cM(\sigma)}\leq\eps,
\]
where $D$ denotes relative entropy.
\end{theorem}

Recall that in the classical setting, conditioning on the two strings made the sampled coordinates independent. In the quantum setting, permutation symmetry lets us set aside a collection $R$ of unused registers such that $I(A:B\mid R)$ is small. If $R$ were classical, we could simply condition on its value and replace each conditional state by the product of its marginals. However, $R$ consists of quantum registers, and measuring them to obtain a classical conditioning variable may destroy the very guarantee we just established.

Our key insight is that any LOCC protocol that distinguishes $\rho_{AB}$ from $\rho_A\otimes\rho_B$ with noticeable advantage must reveal information about $R$ in its transcript, regardless of the number of rounds. Whenever a measurement on $AB$ would reveal significant new information about $R$, symmetry lets us learn just as much by performing it on a spare pair of registers. Since the entropy of $R$ bounds the total information we can extract, this process must stop. Averaging $\rho_{A\mid w}\otimes\rho_{B\mid w}$ over the resulting classical record $w$ gives a single mixture that works for every LOCC protocol.

\paragraph{Concurrent work.} Jeronimo, Wu and Xu~\cite{jeronimo_full_locc_2026} obtain a full-LOCC de Finetti theorem with stronger quantitative bounds in the distinguishability norm, under weaker symmetric-extension assumptions. Their results also extend to separable and PPT measurements and obtain the collapse $\QMA_{\text{SEP}}(m) = \QMA_{\text{PPT}}(m) = \QMA$. While their approach is based on a forging lemma, ours provides a more elementary proof using an alternative information-theoretic argument based on the transcript inequality and conditioning on the original symmetric extension, yielding a direct bound on the measured relative entropy.

\subsection{Applications of LOCC de Finetti}

\noindent\textbf{Optimization over separable states.}
Consider the problem of maximizing the acceptance probability of an explicitly given LOCC measurement over product states. By linearity, allowing arbitrary separable states leaves the optimum unchanged. We relax the problem further by allowing any state that admits a symmetric extension as in \cref{thm:intro-df}. The symmetry that our verifier enforces by random sampling now takes the form of linear constraints in a semidefinite program. For a fixed number of parties and constant additive error, we show that the resulting algorithm runs in time quasipolynomial in the total Hilbert space dimension (\cref{sec:sdp}).

\medskip
\noindent\textbf{Proofs of quantumness and weak quantum money.}
Tomer and Zhandry~\cite{tomer_cryptographic_2026} showed how to obtain weak quantum money from certain proofs of quantumness with classical black-box security reductions, assuming a quantum de Finetti conjecture for LOCC. Their argument requires all $m$ factors in each term of the mixture in \cref{thm:intro-df} to be identical. We show in \cref{sec:tomer-zhandry} that when $\Omega$ is invariant under all permutations of the $mk$ registers, we can take $\sigma=\sum_w p_w\,\tau_w^{\otimes m}$. This resolves their conjecture and establishes the implication under their remaining cryptographic assumptions.

\medskip
\noindent\textbf{Separability testing.}
Given a quantum circuit implementing an isometry $V$, we would like to decide whether some output of $V$ is close in trace norm to a separable state. Gutoski, Hayden, Milner and Wilde~\cite{gutoski_quantum_2015} showed that this problem is $\mathsf{QMA}$-complete under the promise that on no-instances, every output is far from all separable states in the one-way LOCC norm. Replacing the one-way LOCC norm by the full LOCC norm enlarges the set of no-instances. We show in \cref{sec:separable-isometry} that the problem remains $\mathsf{QMA}$-complete for a fixed number of parties and suitable constant thresholds. Our verifier samples one register from each collection as before and runs the circuit for $V$ backwards to test whether the sampled state lies in the image of $V$.

\section{Technical overview}

The main obstacle in extending previous de Finetti arguments
to general LOCC is that the parties may act repeatedly on
their quantum registers. Conditioning on intermediate
measurement outcomes changes the local states, and the product
of the conditional marginals need not describe the evolution
of an initially product state. To overcome this difficulty,
we compare two executions of the same protocol throughout
the entire interaction. Our proof relies on elementary
information-theoretic tools. We illustrate the main ideas
in the bipartite setting.

\medskip
\noindent\textbf{The transcript inequality.}
Our main technical tool is an inequality relating the
distinguishability of a bipartite state from the product
of its marginals to the information revealed during an LOCC
protocol. Let $\omega_{ABR}$ be an arbitrary tripartite
state, where $R$ is a quantum reference on which the protocol
does not act, and let $\cM_T$ be the measurement channel
recording the complete classical transcript $T$.
We show that
\[
    \innerD{\cM_T(\omega_{AB})}
           {\cM_T(\omega_A\otimes\omega_B)}
    \leq I(A:B\mid R)+I(R:T).
\]
The significance of this inequality is that the cost of
interaction is captured by the information that the transcript
reveals about the reference, rather than by the number of
communication rounds.

To establish the inequality, we compare the execution of the
protocol on $\omega_{AB}$ with its execution on
$\omega_A\otimes\omega_B$. Throughout the interaction, we
track the potential
\[
    \Phi_R(\omega,\tau)
    :=
    \innerD{\omega_A}{\tau_A}
    +\innerD{\omega_B}{\tau_B}
    +I(A:B\mid R)_\omega,
\]
where $\omega$ and $\tau$ denote the conditional states
in the two executions at a given transcript history.
The local relative entropies account for discrepancies
between the local states in the two executions, while the
conditional mutual information accounts for the remaining
correlations in the actual execution.

Initially, the local relative entropies vanish.
We show that each local instrument decreases the potential,
on average, by at least the relative entropy of its outcome
distributions, up to the information revealed about $R$.
Summing over the successive operations of the protocol,
the intermediate potentials telescope, yielding the
transcript inequality.

\medskip
\noindent\textbf{Two uses of permutation symmetry.}
The transcript inequality reduces the de Finetti problem
to controlling two information quantities.
Let $\Omega_{A_1\cdots A_k B_1\cdots B_k}$ be an independent
symmetric extension of $\rho_{AB}$, and define the blocks
$C_j=A_jB_j$. We divide the extension into the target
$C_1=AB$, a quantum reference consisting of $a$ blocks
$R=C_2\cdots C_{a+1}$, and $b$ spare blocks available for
auxiliary measurements.

To control the conditional mutual information, we consider
the prefixes $R_\ell=C_2\cdots C_{\ell+1}$ of the reference,
with $R_0$ being the trivial register.
Independent permutation symmetry allows us to exchange
$A_1$ with $A_{\ell+2}$ while keeping $B_1$ and $R_\ell$
fixed. The resulting information quantities can then be
bounded through the chain rule:
\[
    \frac{1}{a}\sum_{\ell=0}^{a-1}
    I(A:B\mid R_\ell)
    \leq \frac{2}{a}(\log d_A+\log d_B).
\]

To control the information revealed about $R$, we exploit
the interchangeability of the target and the spare blocks.
Whenever a measurement of the target can reveal more than
$(\log\dim R)/b$ additional information about $R$, on average
over the previous outcomes, we perform that measurement on
a spare block instead. Since the total classical information
that can be extracted about $R$ is bounded by its entropy,
this procedure must terminate before exhausting the spare
blocks. Writing $W$ for the resulting classical record,
we obtain
\[
    I(R:T\mid W)
    \leq \frac{\log\dim R}{b}
    = \frac{a}{b}(\log d_A+\log d_B)
\]
for every measurement of the target. Crucially, the
conditioning measurement is chosen independently of the
LOCC measurement against which we seek to approximate
the state.

\medskip
\noindent\textbf{Constructing the separable approximation.}
Conditioning on $W$ preserves the permutation symmetry
of the unmeasured registers, so the conditional mutual
information bound continues to hold for every outcome $w$.
Moreover, forgetting the conditioning outcome recovers
the original target state. We therefore construct the
separable approximation by replacing each conditional
state by the product of its marginals,
\[
    \sigma_{AB}
    =\sum_w p_w\,\rho_{A\mid w}\otimes\rho_{B\mid w}.
\]
Combining the transcript inequality with the two bounds
above and joint convexity of relative entropy gives
\[
    D_{\LOCC}(\rho_{AB}\|\sigma_{AB})
    \leq
    \left(\frac{2}{a}+\frac{a}{b}\right)
    (\log d_A+\log d_B).
\]
The two terms reflect the competing roles of the reference:
increasing its size reduces the conditional correlations,
but increases the amount of information that must be
controlled through the spare blocks.

The multipartite argument follows the same structure,
with conditional total correlation replacing conditional
mutual information in the potential. Each local operation
now has $m-1$ passive parties, giving rise to an additional
factor of $m-1$ in the reference-information term.
The conditioning argument and the construction of the
separable approximation remain unchanged, yielding
Theorem~\ref{thm:multi}.





\subsection{Open questions}

\paragraph{Improved upper bounds.} Our proof balances two information budgets, giving a relative-entropy error of order $k^{-1/2}$ at fixed dimensions and number of parties. Can one control the two terms together and achieve $k^{-1}$ with logarithmic dimension dependence? In the fully permutation-invariant setting, a natural target is the one-way relative-entropy bound $O(m^2\log d/(n-m))$, but for arbitrary interaction. A bound that uses the number of communication rounds may clarify where the difficulty of revisiting quantum memories first appears.

\paragraph{Lower bounds and optimality.} What dependence on extension size, local dimension and number of parties is necessary in measured relative entropy? Explicit symmetric families separated from every separable approximation under restricted measurements would help determine whether the cost of the two information budgets is inherent. Lower bounds for a fixed number of rounds could also distinguish a genuine hierarchy from losses introduced by the proof.

\section{Preliminaries}\label{sec:prelim}
\subsection{States, registers and symmetry}
All quantum registers are finite-dimensional. We identify a register $A$ with its Hilbert space, write $d_A=\dim A$, and let $\cD(A)$ denote its density operators. A subscript on a state denotes its register: for example, $\rho_A=\TraceOp_B\rho_{AB}$. 

For $m$ parties we write $A^{(1)},\ldots,A^{(m)}$, with $d_i=\dim A^{(i)}$. We use $A_j^{(i)}\simeq A^{(i)}$ for the $j$th register of party $i$. In the bipartite case the corresponding registers are denoted $A_1,\ldots,A_k$ and $B_1,\ldots,B_k$.

A state on $A^{(1)}\cdots A^{(m)}$ is called \textit{separable} if it is a convex combination of product states~\cite{watrous_theory_2018}. We denote the set of such states by
\begin{equation}
 \Sep(A^{(1)}:\cdots:A^{(m)})
 =\operatorname{conv}\left\{\bigotimes_{i=1}^m\tau_{A^{(i)}}:
 \tau_{A^{(i)}}\in\cD(A^{(i)})\right\}.
\end{equation}
The set is compact and convex in finite dimensions. We use $\Sep(A:B)$ for two parties.

\begin{definition}[Independent symmetric extension]\label{def:extension}
A state $\rho$ on $A^{(1)}\cdots A^{(m)}$ admits an independent symmetric $k$-extension if there exists a state
\[
 \Omega\in\cD\left(\bigotimes_{i=1}^m\bigotimes_{j=1}^k A_j^{(i)}\right)
\]
such that $\Omega_{A_1^{(1)}\cdots A_1^{(m)}}=\rho$, and
\[
 \left(\bigotimes_{i=1}^m U_{\pi_i}^{(i)}\right)\Omega
 \left(\bigotimes_{i=1}^m U_{\pi_i}^{(i)}\right)^\dagger=\Omega
 \qquad\text{for all }\pi_1,\ldots,\pi_m\in S_k,
\]
where $U_{\pi_i}^{(i)}$ permutes the $k$ registers of party $i$ according to $\pi_i$.
\end{definition}

The permutations of distinct parties are independent. In the bipartite case, one may exchange $A_1$ and $A_2$ while leaving every $B$ register fixed. This property is stronger than symmetry under simultaneous permutations of the pairs $A_jB_j$. For instance, a tensor product of $k$ identical entangled pairs has the latter symmetry but not the former. Permutation invariance here means invariance of the density operator under conjugation; it does not require support in the symmetric subspace.


\subsection{Local measurements and communication rounds}
A measurement channel $\cM$ on a register $A$ has the form
\[
 \cM(\rho)=\sum_x\TraceOp(M_x\rho)\,|x\rangle\langle x|,
 \qquad M_x\geq0,\quad\sum_xM_x=\one_A.
\]
We identify the classical output state with its probability distribution (see~\cite{nielsen_quantum_2010,watrous_theory_2018} for measurements and instruments). An instrument retains a quantum output as well: it is a family of completely positive maps $\{\mathcal E_x\}_x$ whose sum is trace preserving. On input $\rho$, its outcome has probability $p_x=\TraceOp\mathcal E_x(\rho)$ and its conditional output is $\mathcal E_x(\rho)/p_x$ when $p_x>0$.

Our model of LOCC follows Chitambar, Leung, Man\v{c}inska, Ozols and Winter~\cite{chitambar_everything_2014}. A communication round consists of one party performing a local instrument and broadcasting its classical outcome to the other parties, who may apply local channels conditioned on that outcome. The next acting party and its instrument may depend on the full previous record, and parties may retain and reuse quantum memory. Local workspaces are permitted, but no shared entanglement or quantum communication is available.

We write $\rLOCC$ for measurements implementable using at most $r$ such communications, followed by a final local readout and classical postprocessing. 
In the multipartite case, one-way LOCC allows successive messages along a fixed order of the parties (and is not necessarily a single broadcast to all parties). 


The \emph{transcript measurement} $\cM_T$ records all the announced outcomes, including the final readout. For a chosen implementation, its final measurement channel can be written $\cM=\mathcal P\circ\cM_T$, where $\mathcal P$ is classical postprocessing. Shared classical randomness can be generated in an initial round; local randomness can be included in a party's instrument.

\subsection{Results from quantum information theory}
We use natural logarithms and the standard entropy conventions of~\cite{wilde_quantum_2017,watrous_theory_2018}. The relative entropy of states is
\[
 D(\rho\|\sigma)=\TraceOp\rho(\log\rho-\log\sigma)
\]
when $\supp\rho\subseteq\supp\sigma$, and $+\infty$ otherwise. For classical distributions we have
\[
 D(p\|q)=\sum_x p_x\log(p_x/q_x),
\]
with the usual zero-probability convention. For a class $\mathsf M$ of measurements, define
\begin{align}
 D_{\mathsf M}(\rho\|\sigma)
 &:=\sup_{\cM\in\mathsf M}\innerD{\cM(\rho)}{\cM(\sigma)},\label{eq:measD}\\
 \measnorm{V}_{\mathsf M}&:=\sup_{\cM\in\mathsf M}\measnorm{\cM(V)}_1 .\label{eq:measnorm}
\end{align}
In particular, we write $D_{\rLOCC}$ and $\measnorm{\cdot}_{\rLOCC}$. We use the full $\ell_1$ norm of an output distribution; total variation distance is one half of that norm. Pinsker's inequality~\cite{wilde_quantum_2017,watrous_theory_2018} gives
\begin{equation}\label{eq:pinsker}
 \measnorm{\rho-\sigma}_{\mathsf M}\leq\sqrt{2D_{\mathsf M}(\rho\|\sigma)}.
\end{equation}

For a state $\omega$, let $H(A)_\omega=-\TraceOp\omega_A\log\omega_A$. We write
\begin{align*}
 H(A\mid R)&=H(AR)-H(R),\\
 I(A:B\mid R)&=H(A\mid R)+H(B\mid R)-H(AB\mid R).
\end{align*}
The state subscript is omitted when the state is clear. Quantities involving a newly produced classical outcome are evaluated on the corresponding actual post-instrument state. The conditioning system in a conditional mutual information may be quantum; only conditioning on a classical outcome is an average over ordinary conditional states.

We use the following standard facts~\cite{wilde_quantum_2017,watrous_theory_2018}. Relative entropy is nonnegative, jointly convex and nonincreasing under channels. Strong subadditivity gives $I(A:B\mid R)\geq0$ and, together with the chain rule,
\begin{equation}\label{eq:chain}
 I(A:BC\mid R)=I(A:B\mid R)+I(A:C\mid BR).
\end{equation}
Conditional mutual information is nonincreasing under channels on either unconditioned system. This follows by dilating a channel to an isometry, then applying \eqref{eq:chain} when its environment is discarded. Finally,
\begin{equation}\label{eq:dimensions}
 0\leq H(A)\leq\log d_A,\qquad I(A:B)\leq2H(A)\leq2\log d_A.
\end{equation}
The second inequality follows from the Araki--Lieb inequality~\cite{nielsen_quantum_2010,wilde_quantum_2017}. If $X$ is classical, then $H(RX)=H(X)+\sum_xp_xH(R\mid X=x)$, so in particular
\begin{equation}\label{eq:cq-budget}
 I(R:X)=H(R)-\sum_xp_xH(R\mid X=x)\leq H(R).
\end{equation}
Here $H(R\mid X=x)$ is the entropy of the normalized conditional state.

Two elementary consequences of the classical-register entropy formula~\cite{wilde_quantum_2017} will be useful. For block-diagonal states with respective weights $p_x,q_x$,
\begin{align}
 &D\left(\sum_xp_x\omega_x\otimes|x\rangle\langle x|\,\middle\|\,
       \sum_xq_x\tau_x\otimes|x\rangle\langle x|\right)\notag\\
 &\hspace{2cm}=D(p\|q)+\sum_xp_xD(\omega_x\|\tau_x).\label{eq:blockD}
\end{align}
Also, if $\bar\omega=\sum_xp_x\omega_x$, then for any fixed state $\tau$ of compatible support,
\begin{equation}\label{eq:ensemble}
 \sum_xp_xD(\omega_x\|\tau)=D(\bar\omega\|\tau)+I(X:U),
\end{equation}
where $U$ is the system of the ensemble $\{p_x,\omega_x\}$. Indeed, on subtracting $D(\bar\omega\|\tau)$, the terms involving $\log\tau$ cancel, and the remainder is $H(U)-\sum_xp_xH(U\mid X=x)$. Conditional mutual information with a classical flag likewise satisfies
\begin{equation}\label{eq:average-cmi}
 I(A:B\mid RX)=\sum_xp_x I(A:B\mid R)_{\omega_x}.
\end{equation}
We will also use the classical chain rule for relative entropy, obtained by factoring the likelihood ratio into conditional likelihood ratios. For $T=(X,Y,Z)$ it reads
\begin{align}
 D(p_T\|q_T)={}&D(p_X\|q_X)
 +\Expect_{x\sim p_X}D(p_{Y\mid x}\|q_{Y\mid x})\notag\\
 &+\Expect_{x,y\sim p_{XY}}D(p_{Z\mid x,y}\|q_{Z\mid x,y}).\label{eq:classical-chain}
\end{align}
The same identity holds for any finite sequence of classical outcomes.

\subsection{Measurement-restricted quantum verification}

A multi-proof quantum Merlin--Arthur protocol has a uniform polynomial-time quantum verifier, receiving $m$ polynomial-size quantum registers promised to be mutually unentangled~\cite{kobayashi_quantum_2003,harrow_testing_2013}. Its accepting effect on input $x$ is an operator $0\leq M_x\leq\one$ on the proof registers, and the rejection effect is $\one-M_x$. The verifier can be described by its binary measurement, together with the requirement of efficient implementability.

\begin{definition}[Measurement-restricted $\QMA$]\label{def:qma-m}
Let $\mathsf M$ be a class of binary measurements on $m$ parties. Following the measurement-restricted verification framework of Harrow and Montanaro~\cite[Section 3 and Appendix C]{harrow_testing_2013}, define $\mathsf{QMA}(m)_{\mathsf M}(c,s)$ to be the class of promise problems $L=(L_{\yes},L_{\no})$ for which there is a uniform polynomial-time quantum verifier with polynomial-size proofs, inducing a measurement $\{M_x,\one-M_x\}\in\mathsf M$ across the $m$ proof registers, such that
\begin{align*}
 x\in L_{\yes}\ &\Longrightarrow\ \exists\rho_1,\ldots,\rho_m:\quad
 \TraceOp\!\left[M_x(\rho_1\otimes\cdots\otimes\rho_m)\right]\geq c,\\
 x\in L_{\no}\ &\Longrightarrow\ \forall\rho_1,\ldots,\rho_m:\quad
 \TraceOp\!\left[M_x(\rho_1\otimes\cdots\otimes\rho_m)\right]\leq s.
\end{align*}
Here each $\rho_i$ is a state on proof register $i$. We write $\mathsf{QMA}(m)_{\mathsf M}$ for the usual thresholds $c=2/3$ and $s=1/3$.
\end{definition}

In the accepting-operator convention of~\cite{harrow_testing_2013}, $\mathsf M$ is instead a set of allowable effects $M_x$. For LOCC the requirement is that the entire binary measurement admit an LOCC realization, so the distinction is immaterial. For SEP and PPT the distinction matters: requiring only the accepting effect to be separable or PPT is weaker than requiring both effects to have that property. Our LOCC promise concerns the measurement itself, not merely separability of $M_x$. We also consider efficiently implementable measurements in the LOCC closure; an efficient LOCC realization need not be supplied. Ordinary $\mathsf{QMA}$ corresponds to one unrestricted proof, and unrestricted $\mathsf{QMA}(m)$ corresponds to $\mathsf M=\mathsf{ALL}$.

\section{A de Finetti theorem for bipartite LOCC}\label{sec:bip}
We begin with two parties. Let $\rho_{AB}$ admit an independent symmetric $k$-extension $\Omega_{A_1\cdots A_kB_1\cdots B_k}$, and identify $A=A_1$ and $B=B_1$. For now we restrict the measurement to a protocol in which Alice acts, Bob responds, and Alice acts once more.

\subsection{The two-way communication setting}
Consider a two-round protocol: Alice sends a message to Bob, Bob sends a reply to Alice, and Alice performs the final local readout:
\begin{align*}
 \text{Alice:}&\quad \mathcal E:A\longrightarrow A'X,\\
 \text{Bob:}&\quad \mathcal F_x:B\longrightarrow B'Y,\\
 \text{Alice:}&\quad \mathcal G_{x,y}:A'\longrightarrow Z.
\end{align*}
Here $X,Y,Z$ are classical registers and $x,y,z$ denote their realizations. The registers $A',B'$ are quantum memories. Alice's final instrument may use the memory she kept after producing $X$. The notation suppresses deterministic, outcome-dependent local channels on the receiving party, which may be included in each round. The complete transcript is $T=(X,Y,Z)$. 

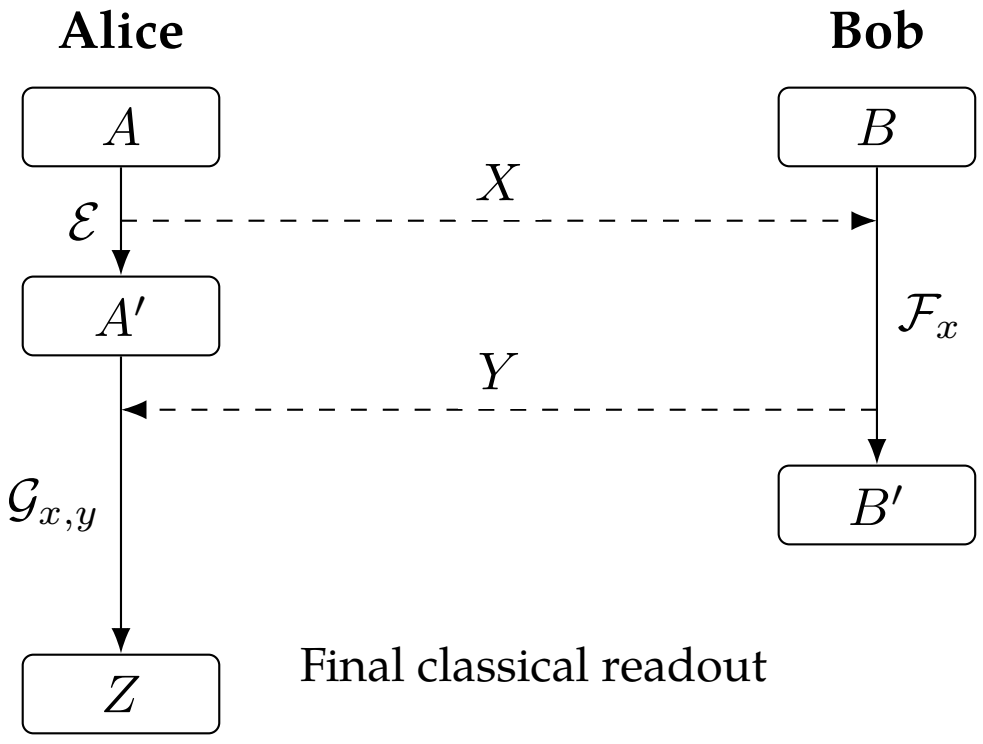
\begin{center}
\begin{tikzpicture}[x=1cm,y=1cm,>=Latex, every node/.style={font=\small}]
 \node[font=\small\bfseries] at (0,0.65) {Alice};
 \node[font=\small\bfseries] at (5,0.65) {Bob};
 \node[draw,rounded corners=2pt,minimum width=1.3cm,minimum height=.52cm] (a) at (0,0) {$A$};
 \node[draw,rounded corners=2pt,minimum width=1.3cm,minimum height=.52cm] (b) at (5,0) {$B$};
 \node[draw,rounded corners=2pt,minimum width=1.3cm,minimum height=.52cm] (aa) at (0,-1.25) {$A'$};
 \node[draw,rounded corners=2pt,minimum width=1.3cm,minimum height=.52cm] (bb) at (5,-2.5) {$B'$};
 \node[draw,rounded corners=2pt,minimum width=1.3cm,minimum height=.52cm] (z) at (0,-3.75) {$Z$};
 \draw[->] (a) -- node[left] {$\mathcal E$} (aa);
 \draw[->] (b) -- node[right] {$\mathcal F_x$} (bb);
 \draw[->] (aa) -- node[left] {$\mathcal G_{x,y}$} (z);
 \draw[->,dashed] (0,-.62) -- node[above,fill=white] {$X$} (5,-.62);
 \draw[->,dashed] (5,-1.87) -- node[above,fill=white] {$Y$} (0,-1.87);
 \node[anchor=west,align=left,font=\footnotesize] at (1.05,-3.55) {Final classical readout};
\end{tikzpicture}
\end{center}

\Needspace{8\baselineskip}
\begin{theorem}[de Finetti theorem for 2-LOCC]\label{thm:aba}
Let $\rho_{AB}$ admit an independent symmetric $k$-extension. For positive integers $a,b$ with $a+b+1\leq k$, there exists a separable state $\sigma_{AB}$ such that for every measurement $\cM$ implemented by such a two-round protocol,
\begin{equation}\label{eq:aba-bound}
 \innerD{\cM(\rho_{AB})}{\cM(\sigma_{AB})}
 \leq\left(\frac{2}{a}+\frac{a}{b}\right)(\log d_A+\log d_B).
\end{equation}
The comparison state is independent of the choice of $\cM$ and of which party acts first.
\end{theorem}

We first state the transcript inequality needed to prove the theorem, and we will then use the symmetric extension to control its two terms. Once these estimates are in place, the separable state is obtained by a direct construction. We give the longer proofs of the transcript inequality and the conditioning lemma after the proof of the theorem.

\subsection{Proof of the bipartite theorem}
\paragraph{The transcript inequality.}
The following estimate is valid for any state $\omega_{ABR}$, without a symmetry assumption. Here $R$ is a quantum reference on which the protocol does not act. The quantity of interest is the relative entropy between the outcomes on $\omega_{AB}$ and on the product of its marginals.

\begin{lemma}[Transcript inequality for two rounds]\label{lem:aba-transcript}
Let $\omega_{ABR}$ be a state, and let $\cM_T$ be the measurement channel of the two-round protocol above, recording the complete transcript $T=(X,Y,Z)$. Then
\begin{equation}\label{eq:aba-transcript}
 \innerD{\cM_T(\omega_{AB})}{\cM_T(\omega_A\otimes\omega_B)}
 \leq I(A:B\mid R)_\omega+I(R:T).
\end{equation}
The information term $I(R:T)$ refers to the actual execution, starting from $\omega_{ABR}$.
\end{lemma}

\paragraph{Why the reference-information term is necessary.}
Suppose $A,B,R$ all contain the same uniform classical bit $U$. Then $I(A:B\mid R)=0$. Yet if Alice and Bob announce their bits, the actual distribution is uniform on $00,11$, whereas the distribution obtained from the product of the marginals is uniform on all four bit pairs. Their relative entropy is $\log 2$. The two announcements reveal $\log 2$ of information about $R$, so the extra term in \eqref{eq:aba-transcript} is exactly what is needed in this example.

This example also shows why one must use the full transcript in that term. If the final output only indicates whether the two announced bits agree, it is constant on the actual state. Its mutual information with $R$ is zero, even though the output distributions under the two inputs remain distinguishable.

\paragraph{The symmetric extension.}\label{sec:blocks}
We now return to the extension $\Omega$. By discarding surplus registers, assume that $k=1+a+b$. Define the blocks
\[
 C_j:=A_jB_j,\qquad j=1,\ldots,k.
\]
In particular, $C_1=AB$ is the system whose state we wish to approximate. We divide the other blocks into two groups. The first $a$ blocks form an untouched quantum reference
\[
 R=C_2\cdots C_{a+1}.
\]
The remaining $b$ blocks, $C_{a+2},\ldots,C_k$, are available for auxiliary measurements. For $0\leq\ell\leq a$, write
\[
 R_\ell=C_2\cdots C_{\ell+1},\qquad R_0\text{ trivial},\quad R_a=R.
\]
Every reference block and every spare block contains both an Alice register and a Bob register. The two groups have different purposes: the first controls conditional correlation, and the second controls information about the reference revealed by a measurement.

\begin{figure}[!htbp]
\centering
\begin{tikzpicture}[x=1cm,y=1cm, every node/.style={font=\small},
 box/.style={draw,rounded corners=2pt,minimum width=1.18cm,minimum height=.56cm,fill=white}]
 \begin{scope}[on background layer]
  \filldraw[fill=gray!9,draw=gray!45,rounded corners=4pt] (-.78,-1.62) rectangle (.78,.87);
  \filldraw[fill=blue!5,draw=blue!40,rounded corners=4pt] (1.1,-1.62) rectangle (4.94,.87);
  \filldraw[fill=teal!5,draw=teal!55,rounded corners=4pt] (5.28,-1.62) rectangle (9.12,.87);
 \end{scope}
 \foreach \x/\j in {0/1,1.9/2,4.14/{a+1},6.08/{a+2},8.32/k}{
   \node at (\x,.52) {$C_{\j}$};
   \node[box] at (\x,-.05) {$A_{\j}$};
   \node[box] at (\x,-.83) {$B_{\j}$};
 }
 \foreach \x in {3.02,7.2}{\node at (\x,-.05) {$\cdots$};\node at (\x,-.83) {$\cdots$};}
 \node[font=\footnotesize] at (0,-1.34) {target};
 \node[font=\footnotesize] at (3.02,-1.34) {$a$ reference blocks};
 \node[font=\footnotesize] at (7.2,-1.34) {$b$ spare blocks};
 \node[font=\footnotesize,text=blue!50!black] at (3.02,-1.98) {kept unmeasured};
 \node[font=\footnotesize,text=teal!60!black] at (7.2,-1.98) {available for measurement};
\end{tikzpicture}
\caption{The symmetric extension is divided into the target, a quantum reference $R$, and spare blocks. Each column is one $C_j$. The reference is never measured.}
\label{fig:blocks}
\end{figure}
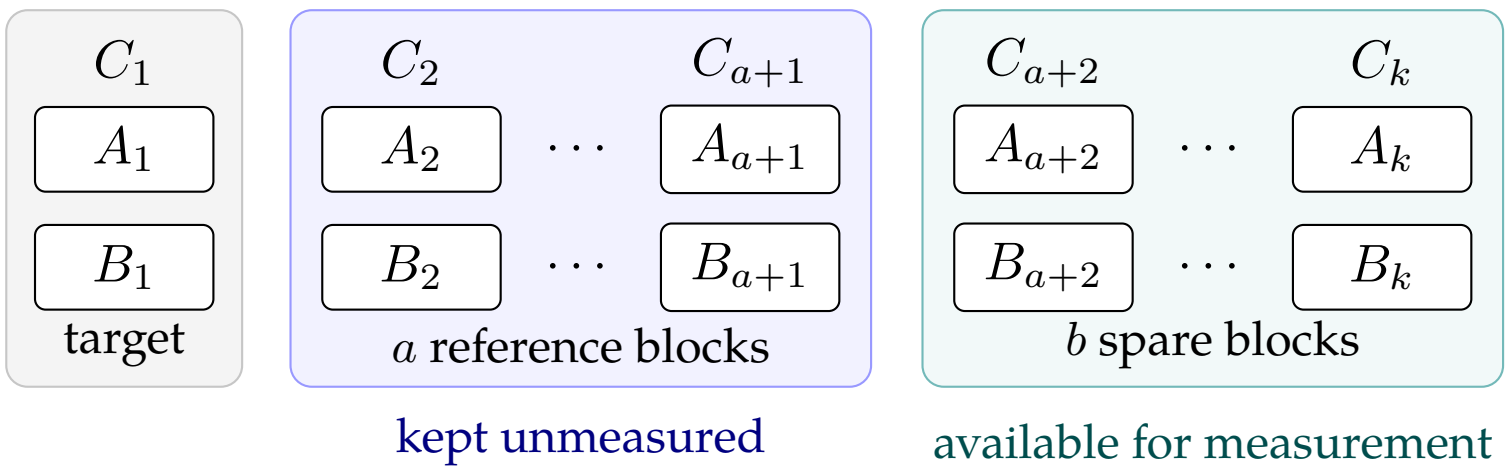

\paragraph{Conditional symmetry.}
We will repeatedly use a simple observation. Measuring a set of registers preserves any symmetry acting only on the unmeasured registers, even after conditioning on an outcome. To see this, let $D$ be the measured system, $U$ the remaining system, and $M_w$ the POVM effect associated with outcome $w$. The unnormalized conditional state on $U$ is
\begin{equation}\label{eq:conditional-state}
 p_w\omega_{U\mid w}
 =\TraceOp_D\big[(\one_U\otimes\sqrt{M_w})\omega_{UD}
 (\one_U\otimes\sqrt{M_w})\big].
\end{equation}
If $V$ is a permutation unitary on $U$ leaving $\omega_{UD}$ invariant, then $V$ commutes with the measurement operators in \eqref{eq:conditional-state}. Hence it also leaves $\omega_{U\mid w}$ invariant. The formula holds for arbitrary measurements on $D$ whose quantum outputs are discarded, because the reduced conditional state depends only on the POVM effect. Moreover, summing \eqref{eq:conditional-state} over $w$ gives $\omega_U$. Thus conditioning preserves the relevant symmetry, and forgetting the outcome leaves the original marginal unchanged.

\paragraph{Controlling the conditional correlations.}\label{sec:sym-bip}
Our first objective is to bound $I(A:B\mid R_\ell)$ for a suitable prefix of the reference. The key is that the terms for different prefix lengths form, after using symmetry, part of a single mutual-information chain rule.

\begin{lemma}[Symmetry and conditional correlation]\label{lem:sym-bip}
Let $\omega$ be independently permutation-invariant on the registers in $C_1,\ldots,C_{a+1}$. Then
\begin{equation}\label{eq:sym-bip}
 \frac1a\sum_{\ell=0}^{a-1} I(A:B\mid R_\ell)_\omega
 \leq \frac{2}{a}(\log d_A+\log d_B).
\end{equation}
\end{lemma}

\begin{proof}
Fix $0\leq\ell<a$. We may exchange $A=A_1$ with $A_{\ell+2}$ while leaving $B=B_1$ and $R_\ell$ fixed. Independent symmetry gives
\[
 I(A:B\mid R_\ell)=I(A_{\ell+2}:B\mid R_\ell).
\]
Adding $B_{\ell+2}$ to the first system can only increase conditional mutual information, by the chain rule and strong subadditivity. Therefore
\begin{equation}\label{eq:swap-bip}
 I(A:B\mid R_\ell)\leq I(C_{\ell+2}:B\mid R_\ell).
\end{equation}
Summing over $\ell$ and recalling that $R_{\ell+1}=R_\ell C_{\ell+2}$, we obtain
\begin{align*}
 \sum_{\ell=0}^{a-1}I(A:B\mid R_\ell)
 &\leq \sum_{\ell=0}^{a-1}I(C_{\ell+2}:B\mid R_\ell)\\
 &=I(C_2\cdots C_{a+1}:B)\\
 &\leq2\log d_B\\
 &\leq2(\log d_A+\log d_B).
\end{align*}
Dividing by $a$ proves the lemma.
\end{proof}

The essential point is that the left side contains $a$ conditional correlations involving the target, while the sum on the right is bounded by the dimension of just one target register. We retain the symmetric, slightly looser bound in \eqref{eq:sym-bip} to use the same expression for both the bipartite and multipartite theorems.

\paragraph{Controlling information about the reference.}
The preceding lemma controls the first term in the transcript inequality, but not the second: the reference $R$ may itself be strongly correlated with the target, and the transcript may reveal substantial information about it. We will condition on measurements of spare blocks so that little additional information about $R$ can be learned from a measurement of the target.

This step does not depend on the bipartite or multipartite structure of the blocks. We state it for an arbitrary collection of interchangeable systems. The only information bound we need is \eqref{eq:cq-budget}, together with $H(R)\leq\log\dim R$.

\begin{lemma}[Conditioning on symmetric systems]\label{lem:condition}
Let $\omega_{RC_1\cdots C_{b+1}}$ be a state invariant under all permutations of the isomorphic systems $C_1,\ldots,C_{b+1}$. There exists a measurement on $C_2,\ldots,C_{b+1}$, with a finite classical outcome $W$, such that for every finite-outcome measurement of $C_1$ with outcome $T$,
\begin{equation}\label{eq:cond-lemma}
 I(R:T\mid W)\leq\frac{\log\dim R}{b}.
\end{equation}
The auxiliary measurement is chosen independently of the measurement of $C_1$. In fact, \eqref{eq:cond-lemma} holds even when the latter measurement is chosen as a function of $W$.
In particular, if $R$ consists of $a$ copies of a bipartite block $AB$, then
\[
 I(R:T\mid W)\leq \frac{a}{b}(\log d_A+\log d_B).
\]
\end{lemma}

In our application, we take the target to be $C_1$ and the spare blocks to be $C_{a+2},\ldots,C_k$, with the reference $R=C_2\cdots C_{a+1}$ fixed. Independent permutation symmetry implies the simultaneous block symmetry required by Lemma~\ref{lem:condition}. Since $\dim R=(d_Ad_B)^a$, its conclusion gives
\begin{equation}\label{eq:bip-leakage}
 I(R:T\mid W)\leq\frac{\log\dim R}{b}
 =\frac{a}{b}(\log d_A+\log d_B).
\end{equation}
This holds for every measurement of the target, not merely for two-round local measurements. The auxiliary measurements themselves are unrestricted POVMs on the spare blocks; they are part of the mathematical construction and need not be implemented by LOCC.

\paragraph{Putting the estimates together.}\label{sec:bip-rounding}
We have now controlled the two terms in Lemma~\ref{lem:aba-transcript}. The remaining argument combines the lemmas and makes the comparison state explicit.

\begin{proof}[Proof of Theorem~\ref{thm:aba}]
Apply Lemma~\ref{lem:condition} to the spare blocks of the extension and let $W$ be the resulting classical record. Let us denote $p_w=\Pr(W=w)$, and $\rho_{AB\mid w}$  the conditional target state. Because the auxiliary measurement acts only outside the target,
\begin{equation}\label{eq:bip-decomposition}
 \rho_{AB}=\sum_wp_w\rho_{AB\mid w}.
\end{equation}
For every outcome of positive probability define $\pi_w=\rho_{A\mid w}\otimes\rho_{B\mid w}$, and set
\begin{equation}\label{eq:bip-sigma}
 \sigma_{AB}:=\sum_wp_w\pi_w
 =\sum_wp_w\,\rho_{A\mid w}\otimes\rho_{B\mid w}.
\end{equation}
This is a separable state, constructed independently of the measurement to be tested.

Fix any two-round protocol of the form described above. Write $\cM_T$ for its measurement channel recording the entire transcript $T$, so the measurement to be tested is $\cM=\mathcal P\circ\cM_T$ for a classical postprocessing $\mathcal P$. For each $w$ and each $\ell=0,\ldots,a-1$, apply Lemma~\ref{lem:aba-transcript} to the conditional state of $ABR_\ell$. It gives
\begin{align*}
 \innerD{\cM_T(\rho_{AB\mid w})}{\cM_T(\pi_w)}
 \leq{}& I(A:B\mid R_\ell)_{\Omega_{\mid w}} +I(R_\ell:T)_{\Omega_{\mid w}},
\end{align*}
where $\Omega_{\mid w}$ is the conditional state on \(ABR\) given \(W=w\).

The second mutual information refers to the state after the target measurement. It is at most $I(R:T)_{\Omega_{\mid w}}$ by data processing on $R$. Average over the $a$ reference prefixes. Conditional symmetry allows us to apply Lemma~\ref{lem:sym-bip} to $\Omega_{\mid w}$, yielding
\begin{equation}\label{eq:bip-pointwise}
 \innerD{\cM_T(\rho_{AB\mid w})}{\cM_T(\pi_w)}
 \leq \frac{2}{a}(\log d_A+\log d_B)+I(R:T)_{\Omega_{\mid w}}.
\end{equation}
It remains to average over $w$. By \eqref{eq:bip-decomposition}, \eqref{eq:bip-sigma}, linearity of the measurement, and joint convexity of relative entropy,
\begin{align*}
 \innerD{\cM_T(\rho_{AB})}{\cM_T(\sigma_{AB})}
 &\leq \sum_wp_w\innerD{\cM_T(\rho_{AB\mid w})}{\cM_T(\pi_w)}\\
 &\leq \frac{2}{a}(\log d_A+\log d_B)+I(R:T\mid W)\\
 &\leq\left(\frac{2}{a}+\frac{a}{b}\right)(\log d_A+\log d_B).
\end{align*}
The last inequality is \eqref{eq:bip-leakage}. Any final output of the protocol is a classical postprocessing of $T$, so data processing gives \eqref{eq:aba-bound} for its measurement channel $\cM$. As $\sigma_{AB}$ was chosen before fixing the protocol, the same state works for every such two-round measurement. Interchanging Alice and Bob in the transcript inequality does not change the construction or the bound.
\end{proof}

\subsection{Proof of the transcript inequality}\label{sec:onestep}\label{sec:aba-transcript}
To prove Lemma~\ref{lem:aba-transcript}, we first analyze one local operation and then apply that estimate to the two messages and the final readout. The one-step estimate must allow arbitrary product comparison states, because the local factors in the product execution may change when we condition on previous messages.
Let $\omega_{ABR}$ be an arbitrary state with an untouched quantum reference $R$. We compare two executions of a protocol, starting from $\omega_{AB}$ and from a product state $\tau_A\otimes\tau_B$. The reference exists only in the actual execution; we do not need to construct a reference extension of the product state.

At any fixed classical history, the state in the second execution is still a product. Indeed, conditioned on a given local outcome, a local branch map changes only the acting party's factor; the receiving party's local channel also acts on its own factor. The same induction applies throughout the protocol. The actual state, by contrast, may have correlations between the parties and with $R$. Even when the initial local marginals coincide, conditioning on an outcome can make the actual marginal of a passive party differ from its counterpart in the product execution. We write $\tau$ for the evolving product state; we do not replace it by the product of the actual conditional marginals.

Define the potential
\begin{equation}\label{eq:phi-bip}
 \Phi_R(\omega,\tau)=D(\omega_A\|\tau_A)+D(\omega_B\|\tau_B)+I(A:B\mid R)_\omega .
\end{equation}
The first two terms measure the differences between the local states in the two executions. The third measures their residual conditional correlations in the actual execution. Each term is nonnegative. The essential observation is that the change in this potential pays for the relative entropy of the next outcome, up to the information that the outcome reveals about $R$.

\begin{lemma}[One-step inequality]\label{lem:one-bip}
Suppose Alice applies the same instrument in the two executions, with classical outcome $X$ and quantum output $A'$. Let $p,q$ be the respective distributions of $X$, and let $\omega_x,\tau_x$ be the normalized conditional states after that instrument. Assume $\supp\omega_{AB}\subseteq\supp(\tau_A\otimes\tau_B)$. Then
\begin{equation}\label{eq:one-bip}
 D(p\|q)+\sum_xp_x\Phi_R(\omega_x,\tau_x)
 \leq \Phi_R(\omega,\tau)+I(R:X).
\end{equation}
The same statement holds when Bob acts, or when the receiving party applies an additional local channel depending on $X$.
\end{lemma}

\begin{proof}
We consider the three terms of the potential separately. All conditional states below are taken only at outcomes of positive actual probability. The support assumption ensures that these outcomes have positive probability also in the product execution, and the corresponding support inclusions persist under the branch maps.

\emph{Alice's local state.} Applying data processing to Alice's instrument, followed by \eqref{eq:blockD}, gives
\begin{equation}\label{eq:alice-d}
 D(\omega_A\|\tau_A)
 \geq D(p\|q)+\sum_xp_xD(\omega_{A'\mid x}\|\tau_{A'\mid x}).
\end{equation}

\emph{Bob's local state.} Before Bob receives the outcome and acts on it, Alice's trace-preserving average operation cannot change his marginal. Thus $\sum_xp_x\omega_{B\mid x}=\omega_B$. In the product execution, Bob's marginal is $\tau_B$ for every outcome. Applying \eqref{eq:ensemble} yields
\begin{equation}\label{eq:bob-d}
 \sum_xp_xD(\omega_{B\mid x}\|\tau_B)
 =D(\omega_B\|\tau_B)+I(X:B).
\end{equation}
The term $I(X:B)$ appears because learning Alice's outcome may change Bob's conditional state even though he has not acted.

\emph{Conditional correlation.} Data processing on Alice's register and the chain rule give
\begin{align}
 I(A:B\mid R)_\omega
 &\geq I(A'X:B\mid R)\notag\\
 &= I(X:B\mid R)+I(A':B\mid RX)\notag\\
 &= I(X:B\mid R)+\sum_xp_x I(A':B\mid R)_{\omega_x}.
 \label{eq:bip-cmi-step}
\end{align}

Adding \eqref{eq:alice-d}--\eqref{eq:bip-cmi-step}, with the terms of the new potential on the left, gives
\begin{equation}\label{eq:balance-bip}
 D(p\|q)+\sum_xp_x\Phi_R(\omega_x,\tau_x)
 \leq \Phi_R(\omega,\tau)+I(X:B)-I(X:B\mid R).
\end{equation}
There is one remaining difference of information quantities. By writing the mutual information $I(X:BR)$ in the two possible orders,
\begin{align*}
 I(X:B)-I(X:B\mid R)
 &=I(X:R)-I(X:R\mid B)\\
 &\leq I(X:R),
\end{align*}
where the inequality is strong subadditivity. Substitution proves \eqref{eq:one-bip}.

If Bob applies a channel depending on $x$ after receiving the outcome, his local relative entropy and the conditional mutual information cannot increase under that channel, while Alice's marginal and $R$ are unchanged. Thus the new potential can only decrease. Interchanging Alice and Bob gives the other direction of communication.
\end{proof}

\begin{proof}[Proof of Lemma~\ref{lem:aba-transcript}]
Start the second execution in $\tau_{AB}=\omega_A\otimes\omega_B$. Its support contains the support of $\omega_{AB}$: positivity implies that $\omega_{AB}$ has no support outside either local marginal support tensored with the other system. In finite dimensions it follows that $\omega_{AB}\leq c\tau_{AB}$ for some finite $c$. Completely positive branch maps preserve this order, so Lemma~\ref{lem:one-bip} applies at every history of positive actual probability.

Let $p_T,q_T$ be the two transcript distributions. Write $\Phi_0$ for the initial potential, and $\Phi_x,\Phi_{xy},\Phi_{xyz}$ for the potentials after the indicated histories, with the current local memories in place of $A,B$. All expectations are in the actual execution. Initially,
\[
 \Phi_0=I(A:B\mid R)_\omega,
\]
since the two local marginals agree.

For Alice's first operation, Lemma~\ref{lem:one-bip} gives
\begin{equation}\label{eq:aba1}
 D(p_X\|q_X)+\Expect_x\Phi_x\leq\Phi_0+I(R:X).
\end{equation}
For Bob's operation at history $x$, apply the same lemma with the roles of the parties interchanged, then average over $x$. Using the classical averaging identity gives
\begin{equation}\label{eq:aba2}
 \Expect_xD(p_{Y\mid x}\|q_{Y\mid x})+\Expect_{x,y}\Phi_{xy}
 \leq\Expect_x\Phi_x+I(R:Y\mid X).
\end{equation}
For Alice's final operation, apply the lemma at every history $(x,y)$ and average again:
\begin{equation}\label{eq:aba3}
 \Expect_{x,y}D(p_{Z\mid x,y}\|q_{Z\mid x,y})+\Expect_{x,y,z}\Phi_{xyz}
 \leq\Expect_{x,y}\Phi_{xy}+I(R:Z\mid XY).
\end{equation}
The mutual informations can all be evaluated using the appropriate marginals of the final reference--transcript state: later operations do not act on $R$ and cannot change a previous transcript marginal when their outcomes are forgotten.

Now add \eqref{eq:aba1}--\eqref{eq:aba3}. The intermediate potentials cancel. By the classical relative-entropy chain rule \eqref{eq:classical-chain} and the mutual-information chain rule \eqref{eq:chain},
\[
 D(p_T\|q_T)+\Expect_{x,y,z}\Phi_{xyz}
 \leq I(A:B\mid R)_\omega+I(R:XYZ).
\]
The final potential is nonnegative. Dropping it yields \eqref{eq:aba-transcript}.
\end{proof}

\subsection{Proof of the conditioning lemma}\label{sec:conditioning}
\begin{proof}[Proof of Lemma~\ref{lem:condition}]
Within this lemma, $C_1$ denotes the target and $C_2,\ldots,C_{b+1}$ the spare blocks; these are a relabeling of the spare blocks in the extension. We will measure spare blocks one at a time, recording the classical outcomes as $W_1,W_2,\ldots$. The decision to stop will be made at a fixed stage, not by selecting favorable outcomes.

Before measuring $C_{j+1}$, let $W_{<j}=(W_1,\ldots,W_{j-1})$ denote the record so far. Consider the following two possibilities.

\smallskip
\noindent\emph{If every measurement of $C_1$, allowed to depend on $W_{<j}$, satisfies}
\begin{equation}\label{eq:stop}
 I(R:T\mid W_{<j})\leq (\log\dim R)/b,
\end{equation}
we stop and output $W=W_{<j}$. This gives the desired conclusion.

\smallskip
\noindent\emph{Otherwise,} there is a family of measurements of $C_1$, one for each value of $W_{<j}$, whose conditional mutual information is strictly greater than $(\log\dim R)/b$. Conditional on any previous record, the unmeasured blocks remain permutation-invariant by \eqref{eq:conditional-state}. In particular, $C_1$ and $C_{j+1}$ are interchangeable while fixing $R$. We can therefore apply that family of measurements to $C_{j+1}$ instead. Calling the resulting outcome $W_j$, we obtain
\begin{equation}\label{eq:gain}
 I(R:W_j\mid W_{<j})>(\log\dim R)/b.
\end{equation}
We then continue to the next spare block.

If the procedure performed all $b$ measurements, \eqref{eq:gain} would hold for every $j=1,\ldots,b$. The mutual-information chain rule would give
\begin{align*}
 I(R:W_1\cdots W_b)
 &=\sum_{j=1}^b I(R:W_j\mid W_{<j}) >\log\dim R.
\end{align*}
This contradicts $I(R:W_1\cdots W_b)\leq H(R)_\omega\leq\log\dim R$, by \eqref{eq:cq-budget} and \eqref{eq:dimensions}, since the record is classical and the average marginal of $R$ has not changed. Thus the procedure must stop at some stage $j\leq b$, and its output $W=W_{<j}$ satisfies \eqref{eq:cond-lemma} for all measurements, including outcome-dependent ones.

Every measurement used here has finitely many outcomes, so there are finitely many histories at each stage. The sequential adaptive measurement, with unused blocks discarded, is a single finite-outcome measurement on the spare systems. If the procedure stops immediately, $W$ is a constant. No optimizing POVM or attainment of a supremum is needed: whenever \eqref{eq:stop} fails, one violating family suffices.
\end{proof}

Notice that the comparison in \eqref{eq:stop} is made for the conditional mutual information averaged over the existing record. We are not claiming that the same threshold holds separately at every outcome. This is precisely the average control needed for constructing a separable mixture.

\subsection{An arbitrary number of rounds}\label{sec:bip-many}
Nothing in Lemma~\ref{lem:one-bip} is specific to the particular two-round speaking order. That order only determines which three instances of the lemma were added. For a general finite-round bipartite protocol with $r$ communication rounds and transcript $T=(X_1,\ldots,X_{r+1})$ including the final readout, write $X_{<t}=(X_1,\ldots,X_{t-1})$. At a fixed history $h=X_{<t}$, the acting party and its instrument are fixed. Let $\Phi_h$ be the potential before the operation. Averaging Lemma~\ref{lem:one-bip} over the history gives
\begin{align}
 &\Expect_hD(p_{X_t\mid h}\|q_{X_t\mid h})+\Expect_{h,x_t}\Phi_{hx_t} \leq\Expect_h\Phi_h+I(R:X_t\mid X_{<t}).
\end{align}
Add these inequalities over $t=1,\ldots,r+1$. The potentials telescope; the two chain rules combine the remaining sums. Since the final potential is nonnegative, we obtain the same transcript inequality \eqref{eq:aba-transcript}, now for arbitrary finite-round bipartite LOCC. The construction of $W$ and $\sigma$ in Section~\ref{sec:bip-rounding} did not depend on the speaking order or the number of rounds. Hence the theorem extends with no change to the comparison state or the bound.

\begin{corollary}[Bipartite de Finetti theorem for arbitrary LOCC]\label{cor:bip}
Under the assumptions of Theorem~\ref{thm:aba}, there exists one separable state $\sigma_{AB}$ such that, simultaneously for all $r\geq1$,
\begin{align*}
 D_{\rLOCC}(\rho_{AB}\|\sigma_{AB})
 &\leq\left(\frac{2}{a}+\frac{a}{b}\right)(\log d_A+\log d_B),\\
 \measnorm{\rho_{AB}-\sigma_{AB}}_{\rLOCC}
 &\leq\sqrt{\left(\frac{4}{a}+\frac{2a}{b}\right)(\log d_A+\log d_B)}.
\end{align*}
\end{corollary}
The second inequality follows from Pinsker's inequality \eqref{eq:pinsker}. For fixed dimensions, taking $a$ of order $\sqrt{k}$ and $b=k-a-1$ yields an error of order $k^{-1/4}$ in the measured norm.

\section{A de Finetti theorem for multipartite LOCC}\label{sec:multi}
We now consider $m$ parties, where party $i$ holds a register $A^{(i)}$. The proof follows the same structure as the bipartite proof. The only new ingredient is the correlation measure that replaces $I(A:B\mid R)$. As in the bipartite case, we first state the transcript inequality, then use symmetry and conditioning to prove the main theorem. The proof of the transcript inequality is given afterwards. The conditioning lemma applies without change.

\Needspace{12\baselineskip}
\begin{theorem}[de Finetti theorem for LOCC]\label{thm:multi}
Let $\rho$ be a state on $A^{(1)}\cdots A^{(m)}$ admitting an independent symmetric $k$-extension, where $m\geq2$ and $d_i=\dim A^{(i)}$. Let $a,b\geq1$ satisfy $a+b+1\leq k$. There exists a single state $\sigma\in\Sep(A^{(1)}:\cdots:A^{(m)})$ such that, for every $r\geq1$,
\begin{equation}\label{eq:main}
 D_{\rLOCC}(\rho\|\sigma)
 \leq \left(\frac{2}{a}+\frac{(m-1)a}{b}\right)\sum_{i=1}^m\log d_i.
\end{equation}
In particular, the same state satisfies
\begin{equation}\label{eq:main-norm}
 \measnorm{\rho-\sigma}_{\rLOCC}
 \leq \sqrt{\left(\frac{4}{a}+\frac{2(m-1)a}{b}\right)\sum_{i=1}^m\log d_i}.
\end{equation}
Both inequalities also hold for the class of finite-output measurements in the closure of LOCC, denoted $\clLOCC$.
\end{theorem}

The quantifier over $r$ is outside the construction of the comparison state: the state $\sigma$ works for arbitrarily long conversations, and for protocols with arbitrary outcome-dependent speaking orders. We prove the finite-round statement first and then pass to the closure in Section~\ref{sec:closure}.

\subsection{Proof of the multipartite theorem}
As in Section~\ref{sec:bip}, we first state the transcript inequality for an arbitrary input state. We then use symmetry and the conditioning lemma to bound its two terms.

\paragraph{The transcript inequality.}
For a state on $A^{(1)}\cdots A^{(m)}R$, define its conditional total correlation by
\begin{equation}\label{eq:total-corr}
 I(A^{(1)}:\cdots:A^{(m)}\mid R)
 :=\sum_{i=1}^m H(A^{(i)}\mid R)-H(\Aall\mid R).
\end{equation}
For $m=2$, this is ordinary conditional mutual information. For general $m$, it can be expanded using the chain rule for conditional entropy:
\begin{equation}\label{eq:tc-chain}
 I(A^{(1)}:\cdots:A^{(m)}\mid R)
 =\sum_{i=2}^m I(A^{(i)}:A^{(1)}\cdots A^{(i-1)}\mid R).
\end{equation}
Indeed, the $i$th summand on the right is
\[
 H(A^{(i)}\mid R)+H(A^{(1)}\cdots A^{(i-1)}\mid R)
 -H(A^{(1)}\cdots A^{(i)}\mid R),
\]
and the last two terms telescope. Strong subadditivity therefore implies that conditional total correlation is nonnegative.

\begin{lemma}[Interactive transcript inequality]\label{lem:transcript-multi}
Let $\omega$ be a state on $A^{(1)}\cdots A^{(m)}R$, and let $\cM_T$ be the measurement channel recording the complete transcript of an arbitrary finite-round LOCC protocol on the $m$ parties, with $R$ untouched. Write $\pi=\bigotimes_{i=1}^m\omega_{A^{(i)}}$. Then
\begin{equation}\label{eq:transcript-multi}
 \innerD{\cM_T(\omega_{\Aall})}{\cM_T(\pi)}
 \leq I(A^{(1)}:\cdots:A^{(m)}\mid R)+(m-1)I(R:T).
\end{equation}
\end{lemma}

The reference is untouched and the mutual information $I(R:T)$ is evaluated in the actual execution. For $m=2$, this is precisely the bipartite transcript inequality for an arbitrary number of rounds. The coefficient $m-1$ accounts for the other parties when one party sends a message. We prove the inequality in the next subsection.

\paragraph{The symmetric extension.}
Let $\Omega$ be the independent symmetric extension of $\rho$. We use exactly the same construction as for Alice and Bob, defining
\[
 C_j:=A_j^{(1)}\cdots A_j^{(m)},\qquad j=1,\ldots,k.
\]
Identify $A^{(i)}=A_1^{(i)}$, so $C_1$ is the target. After discarding surplus blocks, assume $k=1+a+b$ and put
\[
 R_\ell=C_2\cdots C_{\ell+1}\quad (0\leq\ell\leq a),\qquad R=R_a.
\]
The remaining $b$ blocks are the spare systems. All $m$ parties appear in every reference block and in every spare block. Figure~\ref{fig:blocks} applies without change except that each column has $m$ registers rather than two.

\paragraph{Controlling the conditional correlations.}
\begin{lemma}[Multipartite symmetry bound]\label{lem:sym-multi}
Let $\omega$ be independently permutation-invariant on the registers in $C_1,\ldots,C_{a+1}$. Then
\begin{equation}\label{eq:sym-multi}
 \frac1a\sum_{\ell=0}^{a-1}I(A^{(1)}:\cdots:A^{(m)}\mid R_\ell)_\omega
 \leq \frac2a\sum_{i=1}^m\log d_i.
\end{equation}
\end{lemma}

\begin{proof}
Expand the conditional total correlation according to \eqref{eq:tc-chain}. For a fixed $i\geq2$, independently exchange the target registers $A_1^{(1)},\ldots,A_1^{(i-1)}$ with their counterparts in $C_{\ell+2}$. These exchanges fix $A^{(i)}$ and $R_\ell$. Consequently,
\begin{align*}
 I(A^{(i)}:A^{(1)}\cdots A^{(i-1)}\mid R_\ell)
 &= I(A^{(i)}:A_{\ell+2}^{(1)}\cdots A_{\ell+2}^{(i-1)}\mid R_\ell)\\
 &\leq I(A^{(i)}:C_{\ell+2}\mid R_\ell).
\end{align*}
This is the same swap-and-enlarge step as \eqref{eq:swap-bip}. Summing over $\ell$ for this fixed $i$ yields
\[
 \sum_{\ell=0}^{a-1}I(A^{(i)}:C_{\ell+2}\mid R_\ell)
 =I(A^{(i)}:R)\leq 2\log d_i.
\]
Now sum over $i=2,\ldots,m$ and use \eqref{eq:tc-chain}. Enlarging the bound to $2\sum_{i=1}^m\log d_i$ and dividing by $a$ proves the claimed inequality.
\end{proof}

\paragraph{Controlling information about the reference.}
For the second term of \eqref{eq:transcript-multi}, we do not need a new lemma. Independent symmetry implies that the target and spare blocks are interchangeable while fixing the reference. Apply Lemma~\ref{lem:condition} to the target $C_1$ and the $b$ spare blocks, keeping $R$ fixed. We obtain a classical outcome $W$ such that for every target measurement,
\begin{equation}\label{eq:multi-leakage}
 I(R:T\mid W)\leq\frac{\log\dim R}{b}
 =\frac{a}{b}\sum_{i=1}^m\log d_i.
\end{equation}
The last step uses the fact that each of the $a$ reference blocks has dimension $\prod_i d_i$.

\paragraph{Putting the estimates together.}
The two terms in Lemma~\ref{lem:transcript-multi} are now controlled, exactly as in the bipartite proof. We construct one comparison state and then show that it works for every protocol.

\begin{proof}[Proof of the finite-round part of Theorem~\ref{thm:multi}]
Apply the measurement of Lemma~\ref{lem:condition}. Let $p_w$ be the probability of its outcome $w$ and $\rho_{\mid w}$ the corresponding conditional target state. For every outcome of positive probability, define $\pi_w=\bigotimes_{i=1}^m\rho_{A^{(i)}\mid w}$ and set
\begin{equation}\label{eq:multi-sigma}
 \sigma:=\sum_wp_w\pi_w=\sum_wp_w\bigotimes_{i=1}^m\rho_{A^{(i)}\mid w}.
\end{equation}
Then $\sigma$ is separable. Moreover, since the auxiliary measurement acts only outside the target, $\sum_wp_w\rho_{\mid w}=\rho$ by \eqref{eq:conditional-state}. The construction has not used any target measurement. Conditional symmetry ensures that Lemma~\ref{lem:sym-multi} applies to the residual state at each outcome $w$.

Fix any finite-round protocol with transcript measurement $\cM_T$. Applying Lemma~\ref{lem:transcript-multi} conditionally on $w$, with reference $R_\ell$, gives
\begin{align*}
 \innerD{\cM_T(\rho_{\mid w})}{\cM_T(\pi_w)}
 \leq{}&I(A^{(1)}:\cdots:A^{(m)}\mid R_\ell)_{\Omega_{\mid w}} +(m-1)I(R_\ell:T)_{\Omega_{\mid w}}.
\end{align*}
The mutual information involving $T$ is evaluated after the target measurement. By data processing on the reference, $I(R_\ell:T)_{\Omega_{\mid w}}\leq I(R:T)_{\Omega_{\mid w}}$. Average over $\ell=0,\ldots,a-1$ and use Lemma~\ref{lem:sym-multi} to find
\[
 \innerD{\cM_T(\rho_{\mid w})}{\cM_T(\pi_w)}
 \leq\frac2a\sum_{i=1}^m\log d_i+(m-1)I(R:T)_{\Omega_{\mid w}}.
\]
Finally, average over $w$. Joint convexity of relative entropy gives
\begin{align*}
 \innerD{\cM_T(\rho)}{\cM_T(\sigma)}
 &\leq\sum_wp_w\innerD{\cM_T(\rho_{\mid w})}{\cM_T(\pi_w)}\\
 &\leq\frac2a\sum_{i=1}^m\log d_i+(m-1)I(R:T\mid W)\\
 &\leq\left(\frac2a+\frac{(m-1)a}{b}\right)\sum_{i=1}^m\log d_i,
\end{align*}
where the last inequality is \eqref{eq:multi-leakage}. Taking a classical postprocessing of $T$ does not increase relative entropy. Taking the supremum over $\rLOCC$ measurements proves \eqref{eq:main}, simultaneously for all finite $r$, because the construction \eqref{eq:multi-sigma} is independent of $\cM_T$ and $r$. Equation~\eqref{eq:main-norm} follows from \eqref{eq:pinsker}.
\end{proof}

\subsection{Proof of the transcript inequality}\label{sec:multi-info-proof}
To prove Lemma~\ref{lem:transcript-multi}, we generalize the one-step estimate of Lemma~\ref{lem:one-bip}. The subsequent summation is the same as in the bipartite argument. First we record the two properties of conditional total correlation needed for the one-step estimate.

First, conditional total correlation is nonincreasing under a local channel. To see this, write $A^{(-i)}$ for all parties other than $i$. Grouping the terms in \eqref{eq:total-corr} gives
\begin{align*}
 I(A^{(1)}:\cdots:A^{(m)}\mid R)
 ={}&I(A^{(i)}:A^{(-i)}\mid R)\\
 &+I(A^{(1)}:\cdots:A^{(i-1)}:A^{(i+1)}:\cdots:A^{(m)}\mid R).
\end{align*}
The second term is unchanged by a channel on $A^{(i)}$, while the first cannot increase. The total correlation of a single party is understood to be zero.

Second, suppose party $i$ applies an instrument producing a classical outcome $X$ and a quantum memory $A'^{(i)}$. Before the other parties act, expanding the conditional entropies gives
\begin{align}
 &I(A^{(1)}:\cdots:A'^{(i)}X:\cdots:A^{(m)}\mid R)\notag\\
 &\quad=I(A^{(1)}:\cdots:A'^{(i)}:\cdots:A^{(m)}\mid RX)
 +\sum_{j\ne i}I(X:A^{(j)}\mid R).\label{eq:tc-outcome}
\end{align}
For completeness, in subtracting the first term on the right from the left, the acting party's conditional entropy contributes $H(X\mid R)$, and the joint conditional entropy contributes $-H(X\mid R)$, by the entropy chain rule. These contributions cancel. Each passive party contributes $H(A^{(j)}\mid R)-H(A^{(j)}\mid RX)=I(X:A^{(j)}\mid R)$, giving precisely the displayed sum. Equation~\eqref{eq:tc-outcome} is the multipartite version of the decomposition in \eqref{eq:bip-cmi-step}.

As before, compare an actual execution starting from a state $\omega$ with reference $R$ and a second execution starting from a product state $\tau=\bigotimes_{i=1}^m\tau_{A^{(i)}}$. At a fixed transcript history, $A^{(i)}$ denotes the current local memory of party $i$; the product execution remains a product conditioned on that history. The natural extension of \eqref{eq:phi-bip} is
\begin{equation}\label{eq:phi-multi}
 \Phi_R(\omega,\tau)
 :=\sum_{i=1}^m D(\omega_{A^{(i)}}\|\tau_{A^{(i)}})
 +I(A^{(1)}:\cdots:A^{(m)}\mid R)_\omega.
\end{equation}
The potential is nonnegative, and initially its local relative-entropy terms vanish if the product input is the product of the actual marginals.

\begin{lemma}[Multipartite one-step inequality]\label{lem:one-multi}
At a fixed history of an LOCC protocol, suppose party $i$ applies a local instrument, producing outcome $X$ and a new quantum memory. Let $p,q$ be the distributions of $X$ and let $\omega_x,\tau_x$ be the conditional states in the actual and product executions. Assume compatible support as in Lemma~\ref{lem:one-bip}. Then
\begin{equation}\label{eq:one-multi}
 D(p\|q)+\sum_xp_x\Phi_R(\omega_x,\tau_x)
 \leq \Phi_R(\omega,\tau)+(m-1)I(R:X).
\end{equation}
The estimate also holds after any outcome-dependent local channels on the receiving parties.
\end{lemma}

\begin{proof}
The proof is the same as that of Lemma~\ref{lem:one-bip}, except that there are $m-1$ passive parties.

For the acting party, data processing and the classical block decomposition give
\[
 D(\omega_{A^{(i)}}\|\tau_{A^{(i)}})
 \geq D(p\|q)+\sum_xp_xD(\omega_{A'^{(i)}\mid x}\|\tau_{A'^{(i)}\mid x}).
\]
For every passive party $j\ne i$, no-signalling implies $\sum_xp_x\omega_{A^{(j)}\mid x}=\omega_{A^{(j)}}$, and its product-execution marginal remains $\tau_{A^{(j)}}$. Hence \eqref{eq:ensemble} gives
\[
 \sum_xp_xD(\omega_{A^{(j)}\mid x}\|\tau_{A^{(j)}})
 =D(\omega_{A^{(j)}}\|\tau_{A^{(j)}})+I(X:A^{(j)}).
\]
Let $\widetilde A^{(j)}=A^{(j)}$ for $j\ne i$ and $\widetilde A^{(i)}=A'^{(i)}$. Adding the $m$ local estimates yields
\begin{align*}
 &D(p\|q)+\sum_xp_x\sum_{j=1}^m D(\omega_{\widetilde A^{(j)}\mid x}\|\tau_{\widetilde A^{(j)}\mid x})\\
 &\hspace{1.2cm}\leq\sum_{j=1}^mD(\omega_{A^{(j)}}\|\tau_{A^{(j)}})+\sum_{j\ne i}I(X:A^{(j)}),
\end{align*}

Meanwhile, monotonicity of conditional total correlation under the instrument channel and \eqref{eq:tc-outcome} show that
\begin{align*}
 &\sum_xp_x I(A^{(1)}:\cdots:A'^{(i)}:\cdots:A^{(m)}\mid R)_{\omega_x}\\
 &\hspace{1.2cm}\leq I(A^{(1)}:\cdots:A^{(m)}\mid R)_\omega
       -\sum_{j\ne i} I(X:A^{(j)}\mid R).
\end{align*}
Combining the local and correlation estimates, we obtain
\begin{align*}
 D(p\|q)+\sum_xp_x\Phi_R(\omega_x,\tau_x)
 \leq{}&\Phi_R(\omega,\tau)\\
 &+\sum_{j\ne i}\big[I(X:A^{(j)})-I(X:A^{(j)}\mid R)\big].
\end{align*}
Each term in the sum is bounded by $I(X:R)$, by the same two orders of the mutual-information chain rule used in the bipartite proof:
\[
 I(X:A^{(j)})-I(X:A^{(j)}\mid R)
 =I(X:R)-I(X:R\mid A^{(j)})\leq I(X:R).
\]
There are $m-1$ passive parties, giving the factor $m-1$ in \eqref{eq:one-multi}. Any subsequent local channels conditioned on $X$ can only decrease the potential, by data processing of the local relative entropies and conditional total correlation.
\end{proof}

\begin{proof}[Proof of Lemma~\ref{lem:transcript-multi}]
For $r$ communication rounds, write $T=(X_1,\ldots,X_{r+1})$ for the full transcript, including the final readout. Pad early termination with deterministic outcomes. Initially, the potential is $I(A^{(1)}:\cdots:A^{(m)}\mid R)_\omega$. The product of the local marginal supports contains the support of the actual input, so the same support argument as in Lemma~\ref{lem:aba-transcript} applies at all histories.

At a fixed history $h=X_{<t}$, the next acting party is specified by the protocol. Lemma~\ref{lem:one-multi} holds for every choice of that party. Averaging it over the actual history gives
\begin{align*}
 &\Expect_hD(p_{X_t\mid h}\|q_{X_t\mid h})+\Expect_{h,x_t}\Phi_{hx_t} \hspace{1cm}\leq\Expect_h\Phi_h+(m-1)I(R:X_t\mid X_{<t}).
\end{align*}
The intermediate potentials cancel when summed over $t=1,\ldots,r+1$. The remaining two sums are
\begin{align*}
 \sum_{t=1}^{r+1}\Expect_hD(p_{X_t\mid h}\|q_{X_t\mid h})&=D(p_T\|q_T),\\
 \sum_{t=1}^{r+1} I(R:X_t\mid X_{<t})&=I(R:T).
\end{align*}
Both are chain-rule identities. Removing the nonnegative final potential gives \eqref{eq:transcript-multi}.
\end{proof}

This is the only part of the proof that uses the LOCC structure. In particular, there was no assumption that the speakers are visited in a fixed order, that the order is independent of the outcomes, or that a party acts only once. The factor $m-1$ comes from the number of passive parties in a single local operation, not from the number of rounds.

\subsection{Extension to the LOCC closure}\label{sec:closure}

\begin{definition}[LOCC closure]\label{def:locc_closure}
Let
\[
    \finLOCC := \bigcup_{r\geq 1}\rLOCC
\]
be the class of finite-round LOCC measurements. We define
the LOCC closure as
\[
    \clLOCC := \overline{\finLOCC},
\]
where the closure is taken with respect to the diamond norm
for each fixed finite output alphabet.
\end{definition}

The class $\clLOCC$ contains both finite-round and
infinite-round LOCC measurements, as well as measurements
that can be approximated arbitrarily well by LOCC protocols
but need not themselves admit an LOCC implementation
\cite{chitambar_everything_2014}.
Moreover, by \cite[Theorem~2]{chitambar_everything_2014},
every finite-round LOCC measurement with finitely many
final outcomes admits an implementation with finitely
many intermediate outcomes.

\begin{theorem}[Stability under LOCC closure]
\label{thm:locc_closure}
For any two multipartite states $\rho$ and $\sigma$,
\begin{align*}
    D_{\clLOCC}(\rho\|\sigma)
    &= D_{\finLOCC}(\rho\|\sigma),\\
    \measnorm{\rho-\sigma}_{\clLOCC}
    &= \measnorm{\rho-\sigma}_{\finLOCC}.
\end{align*}
\end{theorem}

\begin{proof}
Let $\cM\in\clLOCC$. By definition, there exists a
sequence $(\cM_n)_{n\geq 1}$ in $\finLOCC$ converging
to $\cM$. By lower semicontinuity of relative entropy,
\begin{align*}
    \innerD{\cM(\rho)}{\cM(\sigma)}
    &\leq \liminf_{n\to\infty}
    \innerD{\cM_n(\rho)}{\cM_n(\sigma)}\\
    &\leq D_{\finLOCC}(\rho\|\sigma).
\end{align*}
Taking the supremum over $\cM\in\clLOCC$ yields
\[
    D_{\clLOCC}(\rho\|\sigma)
    \leq D_{\finLOCC}(\rho\|\sigma).
\]
The reverse inequality follows from
$\finLOCC\subseteq\clLOCC$.

Similarly, by continuity of the trace norm,
\begin{align*}
    \measnorm{\cM(\rho-\sigma)}_1
    &=\lim_{n\to\infty}
    \measnorm{\cM_n(\rho-\sigma)}_1\\
    &\leq\measnorm{\rho-\sigma}_{\finLOCC}.
\end{align*}
Taking the supremum and using
$\finLOCC\subseteq\clLOCC$ proves the second equality.
\end{proof}

By Theorem~\ref{thm:locc_closure}, the separable state
$\sigma$ constructed in the proof of
Theorem~\ref{thm:multi} satisfies
\[
    D_{\clLOCC}(\rho\|\sigma)
    \leq
    \left(\frac{2}{a}+\frac{(m-1)a}{b}\right)
    \sum_{i=1}^m\log d_i.
\]
The corresponding distinguishability norm bound follows
from Pinsker's inequality, completing the proof of
Theorem~\ref{thm:multi}.
\subsection{From independent extensions to tensor powers}\label{sec:df}
Theorem~\ref{thm:multi} is stated for independent extensions, so its product factors may live in different spaces and need not be equal. For a permutation-invariant state on identical systems, the usual de Finetti conclusion is a mixture of identical tensor powers. This is an immediate consequence of the construction \eqref{eq:multi-sigma}: the additional symmetry forces the conditional one-site marginals to agree. No new transcript inequality is needed.

\Needspace{13\baselineskip}
\begin{corollary}[de Finetti under interactive local measurements]\label{thm:df}
Let $\omega_{A_1\cdots A_n}$ be a permutation-invariant state on $n$ copies of a $d$-dimensional register $A$, and let $\rho=\omega_{A_1\cdots A_m}$, where $2\leq m\leq n$. Suppose $a,b\geq1$ and $m(a+b+1)\leq n$. There exists a finite-support probability measure $\mu$ on $\cD(A)$ such that, with
\[
 \sigma=\int\tau^{\otimes m}\,\mu(d\tau),
\]
one has simultaneously for every $r\geq1$
\begin{align}
 D_{\rLOCC}(\rho\|\sigma)&\leq
 m\left(\frac2a+\frac{(m-1)a}{b}\right)\log d,\label{eq:df-D}\\
 \measnorm{\rho-\sigma}_{\rLOCC}&\leq
 \sqrt{m\left(\frac4a+\frac{2(m-1)a}{b}\right)\log d}.
 \label{eq:df-norm}
\end{align}
The same measure works for measurements in $\clLOCC$.
\end{corollary}

\begin{proof}
Let $k=\lfloor n/m\rfloor$. Group the first $mk$ registers into $m$ parties by setting
\[
 A_j^{(i)}:=A_{(j-1)m+i},\qquad 1\leq i\leq m,\quad 1\leq j\leq k.
\]
Then the first block $C_1=A_1\cdots A_m$ is the desired marginal, and full permutation symmetry implies independent permutation symmetry of the $k$ registers of each party. Thus the marginal on the first $mk$ registers is an independent symmetric extension of $\rho$.

Apply the construction in Theorem~\ref{thm:multi}. The auxiliary conditioning measurement acts only outside $C_1$ and hence preserves every permutation of the $m$ target registers, not merely permutations within the separately labeled parties. It follows that for each conditioning outcome $w$,
\[
 \rho_{A^{(1)}\mid w}=\cdots=\rho_{A^{(m)}\mid w}=:\tau_w
\]
under the natural identification of all the registers with $A$. Substituting these equal marginals into \eqref{eq:multi-sigma} gives
\[
 \sigma=\sum_wp_w\tau_w^{\otimes m}
 =\int\tau^{\otimes m}\,\mu(d\tau),\qquad
 \mu=\sum_wp_w\delta_{\tau_w},
\]
where $\delta_{\tau_w}$ denotes the point mass at $\tau_w$. The bounds follow by substituting $d_i=d$ for all $i$ in Theorem~\ref{thm:multi}.
\end{proof}


\paragraph{Dependence on $k$.}
The parameter $a$ controls the conditional correlation, whereas $b$ controls the reference information. For a given number of parties, take $a=\lfloor\sqrt{k}\rfloor$ and $b=k-a-1$ for sufficiently large $k$. Both $1/a$ and $a/b$ are then of order $k^{-1/2}$. Writing $L=\sum_i\log d_i$ for this paragraph, Theorem~\ref{thm:multi} gives
\[
 D_{\clLOCC}(\rho\|\sigma)=O_m(Lk^{-1/2}),\qquad
 \measnorm{\rho-\sigma}_{\clLOCC}=O_m(\sqrt L\,k^{-1/4}).
\]
For identical systems, take $k=\lfloor n/m\rfloor$ and $L=m\log d$ to obtain a norm error $O_m(\sqrt{\log d}\,n^{-1/4})$. The subscript on $O_m$ indicates that its constant can depend on $m$. No optimality of the exponent or of the dependence on $m$ is claimed.

\section{Applications}\label{sec:apps}

In this section, we present four applications of our de Finetti theorem.
In \cref{sec:qma}, we establish the collapse of $\mathsf{QMA}(m)_{\LOCC}$
to $\mathsf{QMA}$ for polynomially many provers.
In \cref{sec:sdp}, we give a quasipolynomial-time algorithm for optimizing
LOCC measurement effects over separable states.
In \cref{sec:tomer-zhandry}, we resolve the de Finetti conjecture of
Tomer and Zhandry, obtaining a connection between proofs of quantumness
and weak quantum money under their cryptographic assumptions.
Finally, in \cref{sec:separable-isometry}, we establish
$\mathsf{QMA}$-completeness of the full-LOCC version of the
Separable Isometry Output problem.

\subsection{The collapse of $\mathsf{QMA}(m)_{\LOCC}$}\label{sec:qma}

We first show that polynomially many unentangled proofs can be replaced by a single proof whenever the verifier's measurement is LOCC. To state the quantitative result, let $\mathsf{QMA}_q(m)_{\mathsf M}(c,s)$ denote the class in Definition~\ref{def:qma-m} with total proof length at most $q$ qubits, and let $\mathsf{QMA}_q(c,s)$ denote ordinary QMA with proof length at most $q$ qubits and thresholds $c,s$.

\begin{theorem}[Collapse of $\mathsf{QMA}(m)_{\LOCC}$ to $\mathsf{QMA}$]\label{thm:qma}
Let $m,q$ be polynomially bounded in the input length. For polynomial-time computable parameters $0\leq s<c\leq1$ and $0<\eps<c-s$, with $c-s$ and $\eps$ at least inverse polynomial, we have
\[
 \mathsf{QMA}_q(m)_{\LOCC}(c,s)
 \subseteq
 \mathsf{QMA}_{O(mq^3\eps^{-4})}(c,s+\eps).
\]
In particular, for every polynomially bounded $m\geq1$,
\begin{equation}\label{eq:applications-collapse}
 \mathsf{QMA}(m)_{\LOCC}
 =\mathsf{QMA}.
\end{equation}
\end{theorem}

\begin{proof}
Let $L\in\mathsf{QMA}_q(m)_{\LOCC}(c,s)$, and let $M_x$ be the accepting effect of its verifier on input $x$. In particular, $\{M_x,\one-M_x\}\in\LOCC$ across the partition $A^{(1)}:\cdots:A^{(m)}$. Write $q_i$ for the length of proof $i$, so that $\sum_{i=1}^m q_i\leq q$ and $d_i=2^{q_i}$. The cases $m=1$ or $q=0$ are immediate. Otherwise, set
\[
 a=\left\lceil\frac{2q}{\eps^2}\right\rceil,\qquad
 b=\left\lceil\frac{(m-1)aq}{\eps^2}\right\rceil,\qquad
 N=2^{\lceil\log_2(a+b+1)\rceil}.
\]

The new verifier receives a single proof $\Omega$ on registers $A_j^{(i)}$, where $1\leq i\leq m$ and $1\leq j\leq N$. For each $i$, it independently samples $J_i\in\{1,\ldots,N\}$ uniformly at random. It runs the original verifier on the selected registers $A_{J_1}^{(1)},\ldots,A_{J_m}^{(m)}$ and discards the other registers. The sampling indices are not supplied to the original verifier.

\emph{Completeness.} On a yes-instance, there exist states $\rho_1,\ldots,\rho_m$ such that
\[
 \TraceOp\left[M_x\bigotimes_{i=1}^m\rho_i\right]\geq c.
\]
The honest Merlin sends $\bigotimes_{i=1}^m\rho_i^{\otimes N}$. For every choice of the indices $J_1,\ldots,J_m$, the original verifier receives $\bigotimes_{i=1}^m\rho_i$. Hence the new verifier accepts with probability at least $c$.

\emph{Soundness.} On a no-instance, let $\Omega$ be any state supplied by Merlin. Define its independent permutation average
\begin{equation}\label{eq:twirl}
 \overline\Omega=\frac{1}{(N!)^m}
 \sum_{\pi_1,\ldots,\pi_m\in\mathfrak S_N}
 U_{\pi_1,\ldots,\pi_m}\Omega U_{\pi_1,\ldots,\pi_m}^\dagger,
 \qquad
 U_{\pi_1,\ldots,\pi_m}:=\bigotimes_{i=1}^m U_{\pi_i}^{(i)}.
\end{equation}
Let $C_1=A_1^{(1)}\cdots A_1^{(m)}$ and $\rho=\overline\Omega_{C_1}$. By construction, $\rho$ is independently $N$-extendible. Moreover,
\[
 \rho=\frac{1}{N^m}\sum_{j_1,\ldots,j_m=1}^N
 \Omega_{A_{j_1}^{(1)}\cdots A_{j_m}^{(m)}},
\]
where the marginal registers in each summand are identified with the input registers of the original verifier. Indeed, each tuple $(j_1,\ldots,j_m)$ appears as the first block under exactly $((N-1)!)^m$ of the independent permutations in \eqref{eq:twirl}. Thus $\rho$ is precisely the state received by the original verifier after averaging over the sampling indices. In particular,
\[
 \Pr[\text{accept}\mid\Omega]=\TraceOp(M_x\rho).
\]

Since $a+b+1\leq N$, Theorem~\ref{thm:multi} gives a separable state $\sigma$ satisfying
\[
 \measnorm{\rho-\sigma}_{\LOCC}
 \leq\sqrt{\left(\frac4a+\frac{2(m-1)a}{b}\right)
 \sum_{i=1}^m\log d_i}.
\]
The soundness of the original verifier implies $\TraceOp(M_x\sigma)\leq s$, since $\sigma$ is a convex combination of product states. Also, the binary measurement $\{M_x,\one-M_x\}$ yields
\[
 2\left|\TraceOp[M_x(\rho-\sigma)]\right|
 \leq \measnorm{\rho-\sigma}_{\LOCC}.
\]
Using $\sum_i\log d_i\leq q\log2\leq q$, we therefore obtain
\begin{align*}
 \Pr[\text{accept}\mid\Omega]
 &\leq \TraceOp(M_x\sigma)
       +\frac12\measnorm{\rho-\sigma}_{\LOCC}\\
 &\leq s+\sqrt{\frac{q}{a}+\frac{(m-1)aq}{2b}}\\
 &\leq s+\eps,
\end{align*}
where the last inequality follows from the choices of $a$ and $b$.

The new proof has at most $Nq$ qubits. Since $N<2(a+b+1)$, $a=O(q\eps^{-2})$ and $b=O(mq^2\eps^{-4})$, its length is $O(mq^3\eps^{-4})$. The verifier runs in polynomial time: sampling the indices requires $m\log_2 N$ random bits, and routing the selected registers and running the original circuit require polynomial time. 

\end{proof}

\subsection{Quasipolynomial-time optimization over separable states}\label{sec:sdp}

Let $M$ be an effect on $A^{(1)}\cdots A^{(m)}$ such that $\{M,\one-M\}\in\clLOCC$. We consider the problem of approximating
\[
 h_{\Sep}(M):=\max_{\sigma\in\Sep(A^{(1)}:\cdots:A^{(m)})}\TraceOp(M\sigma)
 =\max_{\substack{\rho_i\in\cD(A^{(i)})\\1\leq i\leq m}}
 \TraceOp\left[M\bigotimes_{i=1}^m\rho_i\right].
\]
The equality follows from linearity and the definition of separability. We approximate this optimization by a semidefinite program over independent symmetric extensions.

\begin{theorem}[Optimization over separable states]\label{thm:sep-optimization}
Let $d_i=\dim A^{(i)}$, $L=\sum_{i=1}^m\log d_i$, and let $M$ be an explicitly given rational effect satisfying $\{M,\one-M\}\in\clLOCC$. For every rational $0<\eps\leq1$, there is an algorithm that computes a value $\widehat h(M)$ satisfying
\[
 h_{\Sep}(M)\leq\widehat h(M)\leq h_{\Sep}(M)+\eps
\]
in time
\[
 \exp\bigl(O(mL^3\eps^{-4})\bigr)\,\poly(B),
\]
where $B$ is the bit length of the input (including the accuracy parameter). In particular, for fixed $m$ and $\eps$, the algorithm runs in quasipolynomial time in the total Hilbert-space dimension, with polynomial dependence on the input precision.
\end{theorem}

\begin{proof}
The cases $m=1$ or $L=0$ reduce to ordinary eigenvalue computation. Otherwise, let $A_j^{(i)}\simeq A^{(i)}$ for $1\leq i\leq m$ and $1\leq j\leq k$, and write $C_1=A_1^{(1)}\cdots A_1^{(m)}$. Define the semidefinite program
\begin{align*}
 &h_k(M):={}\max_{\Omega}\ \TraceOp[(M\otimes\one)\Omega]\\
 \text{subject to}\quad
 &\Omega\geq0,\qquad \TraceOp(\Omega)=1,\\
 &U_{(j\ j+1)}^{(i)}\Omega\bigl(U_{(j\ j+1)}^{(i)}\bigr)^\dagger=\Omega,
 \qquad 1\leq i\leq m,\quad 1\leq j<k,
\end{align*}
where $M$ acts on $C_1$ and $U_{(j\ j+1)}^{(i)}$ exchanges the $j$-th and $(j+1)$-st registers of party $i$. Since adjacent transpositions generate $\mathfrak S_k$, the feasible states are precisely the independently permutation-invariant extensions.

For every separable state $\sigma=\sum_w p_w\bigotimes_{i=1}^m\rho_{i,w}$, the state
\[
 \Omega=\sum_w p_w\bigotimes_{i=1}^m\rho_{i,w}^{\otimes k}
\]
is feasible and satisfies $\Omega_{C_1}=\sigma$. Therefore $h_{\Sep}(M)\leq h_k(M)$.

Conversely, let $\Omega$ be any feasible state and set $\rho=\Omega_{C_1}$. For positive integers $a,b$ with $a+b+1\leq k$, Theorem~\ref{thm:multi} gives a separable state $\sigma$ such that
\begin{align*}
 \TraceOp[(M\otimes\one)\Omega]
 &=\TraceOp(M\rho)\\
 &\leq\TraceOp(M\sigma)+\frac12\measnorm{\rho-\sigma}_{\clLOCC}\\
 &\leq h_{\Sep}(M)+\sqrt{\left(\frac1a+\frac{(m-1)a}{2b}\right)L}.
\end{align*}
Maximizing over $\Omega$ gives
\[
 0\leq h_k(M)-h_{\Sep}(M)
 \leq\sqrt{\left(\frac1a+\frac{(m-1)a}{2b}\right)L}.
\]

Choose
\begin{equation}\label{eq:application-extension-size}
 a=\left\lceil\frac{8L}{\eps^2}\right\rceil,\qquad
 b=\left\lceil\frac{4(m-1)aL}{\eps^2}\right\rceil,\qquad
 k=a+b+1.
\end{equation}
These parameters give $h_k(M)-h_{\Sep}(M)\leq\eps/2$. The same parameters also ensure that every independently $k$-extendible state is within $\eps$ of a separable state in the $\clLOCC$ norm. We will use the latter observation in the remaining applications. For an algorithm, the ceilings may be computed using the integer upper bound $\sum_i\lceil\log_2 d_i\rceil$ in place of $L$, without changing the asymptotic bounds.

We have $k=O(mL^2\eps^{-4})$. The matrix dimension of the SDP is
\[
 \prod_{i=1}^m d_i^k
 =\exp(kL)=\exp\bigl(O(mL^3\eps^{-4})\bigr).
\]
The constraints are rational and the maximally mixed state is strictly feasible relative to the affine subspace defined by the equality constraints. In that subspace the feasible set contains a Frobenius-norm ball of radius equal to the reciprocal of the matrix dimension around the maximally mixed state, and is contained in a ball of radius two. Thus standard polynomial-time weak optimization for semidefinite programs computes a value $\widetilde h$ with $|\widetilde h-h_k(M)|\leq\eps/4$ in time polynomial in the explicit SDP size and input bit length. Setting $\widehat h(M)=\widetilde h+\eps/4$ yields
\[
 h_{\Sep}(M)\leq h_k(M)\leq\widehat h(M)
 \leq h_k(M)+\eps/2\leq h_{\Sep}(M)+\eps,
\]
as required.
\end{proof}

\subsection{Proofs of quantumness and weak quantum money}\label{sec:tomer-zhandry}

Tomer and Zhandry~\cite{tomer_cryptographic_2026} establish a connection between proofs of quantumness admitting classical black-box security reductions and the existence of weak quantum-money minischemes, conditional on a de Finetti theorem for general LOCC (their Conjecture~1). The conjecture requires approximation by mixtures of identical tensor powers, rather than arbitrary separable states. Corollary~\ref{thm:df} establishes precisely this form of approximation.

\begin{corollary}[Tomer--Zhandry's de Finetti conjecture]\label{cor:tz}
Let $q(\lambda),\nu(\lambda),w(\lambda)$ be positive polynomially bounded functions, with $q,w$ integer-valued and $\nu\geq1$. There exists a polynomially bounded $n(\lambda)$ such that every permutation-invariant state $\omega$ on $n(\lambda)$ registers of $w(\lambda)$ qubits admits a probability measure $\mu$ on $w(\lambda)$-qubit density operators satisfying
\[
 \measnorm{\omega_{A_1\cdots A_{q(\lambda)}}-
      \int\tau^{\otimes q(\lambda)}\,\mu(d\tau)}_{\LOCC}
 \leq\frac{1}{\nu(\lambda)}.
\]
For $q\geq2$, it suffices to take $n(\lambda)=O(q(\lambda)^4w(\lambda)^2\nu(\lambda)^4)$.
\end{corollary}

\begin{proof}
Suppress the security parameter and set $m=q$, $d=2^w$, $L=m\log d$ and $\eps=1/\nu$. For $m=1$ the approximation is exact. Otherwise, choose $a,b,k$ as in \eqref{eq:application-extension-size} and let $n=mk$. Corollary~\ref{thm:df} gives a probability measure $\mu$ such that
\begin{align*}
 \measnorm{\omega_{A_1\cdots A_m}-\int\tau^{\otimes m}\,\mu(d\tau)}_{\LOCC}^2
 &\leq\frac{4L}{a}+\frac{2(m-1)aL}{b}\\
 &\leq\eps^2=\frac{1}{\nu^2}.
\end{align*}
Since $k=O(mL^2\eps^{-4})$ and $L=mw\log2$, the total number of registers is $n=mk=O(q^4w^2\nu^4)$. If a polynomial function of the security parameter is required, take any polynomial upper bound on $n$ and discard the surplus registers.
\end{proof}

We use the definitions of proofs of quantumness, classical black-box reductions and weak quantum-money minischemes from~\cite{tomer_cryptographic_2026}.

\begin{corollary}[Weak quantum money from proofs of quantumness]\label{cor:tz-money}
Under the hypotheses of Tomer and Zhandry's Theorem~8.2, a constant-round public-coin proof of quantumness with overwhelming correctness and a classical black-box reduction to a falsifiable assumption secure against quantum polynomial-time adversaries implies the existence of uniform infinitely-often $\poly(\lambda)$-weak quantum-money minischemes.
\end{corollary}

\begin{proof}
Theorem~8.2 of~\cite{tomer_cryptographic_2026} establishes this implication conditional on their Conjecture~1, which follows from Corollary~\ref{cor:tz}.
\end{proof}

\subsection{Separability testing for isometries}\label{sec:separable-isometry}
Gutoski, Hayden, Milner and Wilde~\cite{gutoski_quantum_2015} showed that Separable Isometry Output is QMA-complete when the no-promise is expressed in the one-way LOCC norm. We extend this result to the full LOCC norm.

\begin{definition}[Separable Isometry Output, full-LOCC version]\label{def:locc-isometry}
Fix $0\leq\alpha<\beta\leq2$. The input is a polynomial-size unitary circuit with clean auxiliary inputs, implementing an isometry $V:S\to C_1$, where $C_1=A^{(1)}\cdots A^{(m)}$ is partitioned into $m\geq2$ output registers. The two promises are
\begin{align*}
 \text{Yes:}\quad&\min_{\rho\in\cD(S)}\min_{\sigma\in\Sep}
   \measnorm{V\rho V^\dagger-\sigma}_1\leq\alpha,\\
 \text{No:}\quad&\min_{\rho\in\cD(S)}\min_{\sigma\in\Sep}
   \measnorm{V\rho V^\dagger-\sigma}_{\clLOCC}\geq\beta.
\end{align*}
Here separability and the LOCC norm are with respect to the indicated output partition.
\end{definition}

Since the one-way LOCC norm is at most the full LOCC norm, this formulation allows a larger set of no-instances while preserving the yes-promise.

\begin{theorem}[QMA-completeness of Separable Isometry Output]\label{thm:locc-isometry}
The problem in Definition~\ref{def:locc-isometry} is in QMA whenever $\beta^2/4-\alpha/2$ is positive and at least inverse polynomial in the input length, with efficiently specified promise parameters. In particular, for every fixed $m\geq2$ and constants $0<\alpha<\beta^2/2$ and $0<\beta<2$, it is QMA-complete.
\end{theorem}

\begin{proof}
\emph{Membership.}
Let $P=VV^\dagger$ be the orthogonal projector onto the
image of $V$. Choose $k$ as in
\eqref{eq:application-extension-size}, so that every
independently $k$-extendible state is within $\eps$ of
a separable state in the $\clLOCC$ norm.

The verifier receives a state $\Omega$ on registers
$A_j^{(i)}$, for $1\leq i\leq m$ and $1\leq j\leq k$.
As in the proof of Theorem~\ref{thm:qma}, it independently
samples one register of each party and performs the
measurement $\{P,\one-P\}$ on the selected registers,
accepting on outcome $P$. This measurement can be
implemented efficiently by reversing the unitary circuit
implementing $V$ and checking that the auxiliary registers
are in the all-zero state.

\emph{Completeness.}
Suppose there exist states $\rho$ and $\sigma\in\Sep$
such that
\[
    \measnorm{V\rho V^\dagger-\sigma}_1\leq\alpha.
\]
Writing $\sigma=\sum_w p_w\bigotimes_{i=1}^m\rho_{i,w}$,
Merlin sends the independent symmetric extension
\[
    \Omega=\sum_w p_w
    \bigotimes_{i=1}^m\rho_{i,w}^{\otimes k}.
\]
Every sampled collection of registers has marginal
$\sigma$. Since $\TraceOp(PV\rho V^\dagger)=1$,
the acceptance probability satisfies
\[
    \TraceOp(P\sigma)
    \geq 1-\frac12
    \measnorm{V\rho V^\dagger-\sigma}_1
    \geq 1-\frac{\alpha}{2}.
\]

\emph{Soundness.}
Let $\Omega$ be an arbitrary witness and let $\tau$ be
the state obtained by averaging over the sampling indices.
As in the proof of Theorem~\ref{thm:qma}, $\tau$ is
independently $k$-extendible. Hence there exists
$\sigma\in\Sep$ such that
$\measnorm{\tau-\sigma}_{\clLOCC}\leq\eps$.

By the no-promise, every state $\xi$ supported on the
image of $V$ satisfies
\begin{align*}
    \beta
    &\leq \measnorm{\xi-\sigma}_{\clLOCC}\\
    &\leq \measnorm{\xi-\tau}_1+\eps.
\end{align*}
Let $p=\TraceOp(P\tau)$ be the acceptance probability.
If $p>0$, the state $\xi=P\tau P/p$ is supported on
the image of $V$. By the gentle measurement lemma,
\[
    \beta-\eps
    \leq \measnorm{\xi-\tau}_1
    \leq 2\sqrt{1-p}.
\]
Consequently,
\[
    p\leq 1-\frac{(\beta-\eps)^2}{4},
\]
which also holds when $p=0$.

The completeness--soundness gap is therefore at least
\[
    \frac{(\beta-\eps)^2}{4}-\frac{\alpha}{2}.
\]
Whenever $\beta^2/4-\alpha/2$ is positive and at least
inverse polynomial, we can choose an inverse-polynomial
$\eps<\beta$ sufficiently small to preserve an
inverse-polynomial gap. The witness length is polynomial
by our choice of $k$, and standard QMA amplification
establishes membership in $\mathsf{QMA}$.

\emph{Hardness.}
By \cite[Proposition~5.5]{gutoski_quantum_2015},
the one-way LOCC version of the bipartite Separable
Isometry Output problem is $\mathsf{QMA}$-hard for
constants $\alpha>0$ and $\beta<2$ with $\alpha<\beta$.
Since
\[
    \measnorm{\xi}_{1\text{-}\LOCC}
    \leq \measnorm{\xi}_{\clLOCC},
\]
every no-instance of the one-way version is also a
no-instance of the full-LOCC version, while the yes-promise
is identical. Hardness for $m>2$ follows by appending
$m-2$ registers in fixed pure states.
\end{proof}

\section*{Acknowledgments}
MR thanks Tony Metger for bringing this problem to his attention, and is grateful to him, Fermi Ma, Sabee Grewal, and Kunal Marwaha for helpful discussions.

\paragraph{Disclaimer.} In light of the concurrent work of \cite{jeronimo_full_locc_2026}, we have decided to make this preliminary version of our manuscript available. The exposition, presentation, and discussion of the results will be refined in a subsequent version.

\paragraph{AI Disclosure}
Generative AI (OpenAI's ChatGPT) played a substantial role in the development of the mathematical results presented in this work. Initial attempts to establish the quantum de Finetti theorem for 2-LOCC using 5.6 Sol did not yield satisfactory results. The turning point was the authors' suggestion to keep track of the entire classical transcript of the measurement protocol. Building on this idea, the AI derived the first version of the result. The mathematical results were subsequently strengthened and the proofs refined using 6.0 Astra and 6.2 Sol. 6.2 Sol was also used extensively in drafting, organizing, and editing the manuscript. The authors take fully responsibility for the content and correctness of this work.

\bibliographystyle{alpha}
\bibliography{references}

\end{document}